\documentclass{article}
\usepackage{iclr2027_conference,times}

\usepackage{amsmath,amsfonts,bm}

\def\eqref#1{equation~\ref{#1}}

\def\1{\bm{1}}

\DeclareMathAlphabet{\mathsfit}{\encodingdefault}{\sfdefault}{m}{sl}
\SetMathAlphabet{\mathsfit}{bold}{\encodingdefault}{\sfdefault}{bx}{n}

\usepackage{hyperref}
\hypersetup{hidelinks,hypertexnames=false}
\usepackage{url}
\usepackage{booktabs}
\usepackage{multirow}
\usepackage{float}
\usepackage{placeins}
\usepackage{needspace}
\usepackage{graphicx}
\usepackage{amsmath,amssymb,mathtools}
\usepackage{microtype}
\usepackage{xcolor}

\title{Molecularizing Modern AI Models}

\author{Toshiaki Koike-Akino\\Mitsubishi Electric Research Laboratories (MERL), 201 Broadway, Cambridge, MA 02139, USA}

\iclrfinalcopy

\begin{document}
\maketitle

\begin{abstract}
Molecular computation offers chemical parallelism and direct operation in biochemical environments, but modern neural networks are not written for resource-limited molecular substrates. We study \emph{molecularization}: a learning-and-compilation transformation of pretrained neural modules into resource-aware molecular programs. A molecularized student adapts to non-ideal primitives; molecular architecture search (MAS) proposes structures under compiler-level budgets; an independent validation split selects between MAS and matched saliency candidates; hard commitment is followed by recovery; and the committed program is lowered toward autonomous CRN/DSD/DNA execution. Across Qwen3-0.6B, 1.7B, and 4B, one frozen protocol over 27 model--budget operating points yields zero observed selector regret relative to a post-hoc evaluation oracle, with two switches away from MAS at extreme 1.7B budgets. Frozen WikiText choices also match the post-hoc candidate oracle at all six evaluation-only LAMBADA probes. Matched SmolLM2 ablations separate substrate-adaptation and post-commit-recovery gains, while Mamba transfers the adapt--commit--recover principle beyond Transformers. The compiler further lowers phased blocks to one-pot DSD/DNA control, where sequence-resolved mass-action simulations quantify autonomous clock cost. Overall, molecularization jointly optimizes task fidelity, molecular resources, structure, and autonomy rather than treating chemistry as post-processing.
\end{abstract}

\section{Introduction}
Modern AI models are optimized for digital accelerators: standard implementations assume high-precision arithmetic, freely reusable memory, explicit sequencing, and deployment objectives such as FLOPs or parameter count. Molecular computation obeys a different contract. Chemical species are state, reactions are operators, kinetics introduce non-ideal dynamics, fuel is finite, and execution is naturally concurrent. Translating a pretrained neural network into molecules is therefore not a matter of replacing matrix multiplication with a biochemical lookup table; it is a \emph{compiler problem coupled to learning}. Appendix~\ref{app:motivation} reviews the broader physical motivations--parallelism, compute/state co-location, chemical free energy, density, autonomy, and biochemical interfaces--together with their scaling limits.

Molecular programming has established that chemical reaction networks (CRNs) can express rich computation and can be systematically realized with DNA strand displacement (DSD)~\citep{soloveichik2010dna,qian2011digital,chen2013controllers,srinivas2017enzymefree}. DNA neural circuits further demonstrated molecular pattern classification and winner-take-all inference~\citep{qian2011neural,cherry2018wta}. These systems, however, are typically designed for a molecular algorithm from the outset. In the opposite direction, modern model compression and neural architecture search optimize digital deployment objectives~\citep{hinton2015distill,liu2019darts,molchanov2019importance,frantar2023sparsegpt,sun2023wanda}. Neither line directly answers a question that becomes central when AI is executed molecularly: \emph{how should a pretrained modern neural block change when the target is a non-ideal, resource-limited chemical system that must execute autonomously?}

We call this cross-layer transformation \emph{molecularization}: the pipeline maps a digital teacher to molecular primitives, adapts them, searches structural gates under molecular budgets, then commits and recovers. Because local structural objectives need not predict whole-model quality, an independent validation split selects fully built candidates before untouched evaluation.

The central departure is bidirectional coupling: molecular non-idealities define what must be adapted; compiler costs reshape structure; hard commitment creates a second recovery problem; and autonomous execution trades external interventions for internal control reactions. The relevant Pareto frontier is therefore task fidelity versus molecular resources and autonomy under a physically realizable execution policy.

\begin{figure}[t]
\centering
\includegraphics[width=0.99\linewidth]{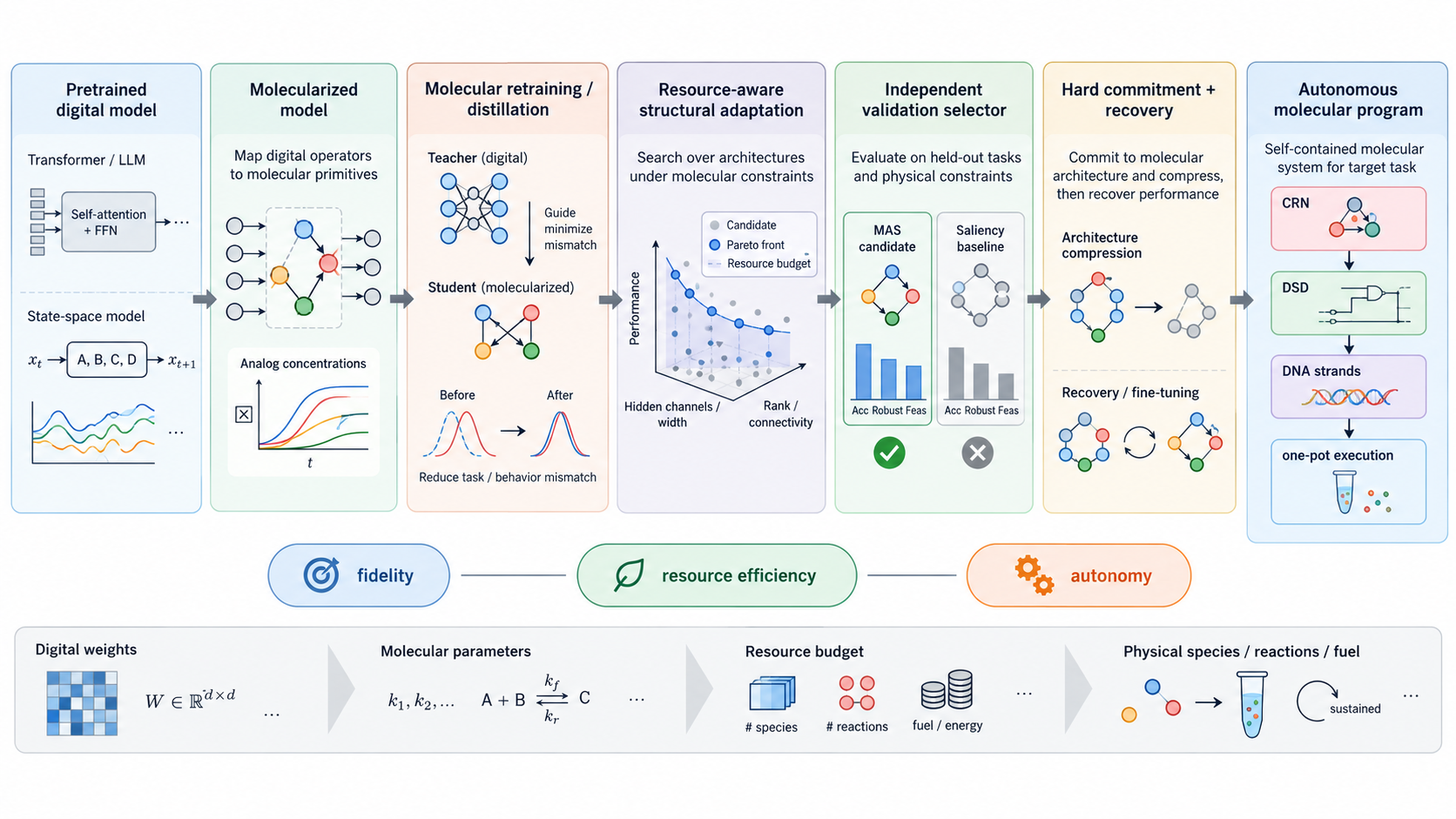}
\caption{Conceptual view of molecularization from a pretrained digital model through substrate adaptation, resource-aware structural candidates, independent candidate selection, hard commitment and recovery, and autonomous CRN/DSD/DNA execution.}
\label{fig:pipeline}
\end{figure}

Our experiments span complementary axes. SmolLM2~\citep{allal2025smollm2} provides matched-treatment attribution of adaptation, commitment, and recovery. Under one frozen protocol, Qwen3-0.6B, 1.7B, and 4B~\citep{yang2025qwen3} yield 27/27 selector--oracle matches across a dense 90--10\% selected-MLP sweep; the frozen WikiText~\citep{merity2017pointer} choices also match all six evaluation-only English-LAMBADA probes~\citep{paperno2016lambada}. Mamba~\citep{gu2024mamba} tests architecture transfer beyond Transformers.

We finally connect the ML/compiler pipeline to autonomous execution: SwiGLU and Mamba are lowered from externally staged computations into one-pot programs, and sequence-resolved DSD co-design reaches 5.92 phase-progress cycles with 23/24 bounded perturbation cases passing.

Our contributions are:
\begin{itemize}
    \item a bidirectional learning--compiler molecularization pipeline in which substrate error changes the learned student and compiler-level molecular costs change the structure being learned, followed by hard commitment and recovery;
    \item a candidate-selection protocol that prevents evaluation leakage when locally optimized MAS is not the whole-model winner;
    \item cross-scale and cross-architecture evidence on pretrained Qwen3, SmolLM2, and Mamba, including a dense 27-point Qwen3 molecular-budget sweep; and
    \item a compiler path from modern neural blocks to autonomous one-pot CRN/DSD execution, with explicit validation boundaries and sequence-resolved control modeling.
\end{itemize}

\section{Related Work}
\paragraph{Molecular programming and DSD.}
CRNs abstract programmable chemical dynamics and can be systematically realized in DNA with strand displacement~\citep{soloveichik2010dna,zhang2009toehold,qian2011digital,chen2013controllers}. Visual DSD and CRN++ raise the level of abstraction~\citep{lakin2011visual,vasic2018crnpp}, while enzyme-free systems demonstrate autonomous nonlinear DNA dynamics~\citep{srinivas2017enzymefree}. We instead start from pretrained neural modules and jointly optimize adaptation, structure, and molecular resources across the hierarchy.

\paragraph{Molecular neural computation.}
DSD networks have implemented Hopfield-like computation, linear-threshold networks, and large winner-take-all classifiers~\citep{qian2011neural,cherry2018wta}; recent reviews survey molecular classifiers and diagnostic potential~\citep{kieffer2023classification}. We instead molecularize selected operators in pretrained Transformer/SSM language models under explicit molecular budgets and non-idealities.

\paragraph{Distillation, differentiable search, and pruning.}
Knowledge distillation constrains a student with a teacher~\citep{hinton2015distill}, differentiable architecture search relaxes discrete choices~\citep{liu2019darts}, and structured pruning estimates neuron/channel importance before commitment~\citep{liu2017slimming,molchanov2019importance}; SparseGPT and Wanda extend pruning to modern LLM scales~\citep{frantar2023sparsegpt,sun2023wanda}. Molecularization reuses these ideas but judges structure by molecular compiler costs and autonomous physicalization, not only parameter/FLOP sparsity. Appendix~\ref{app:related-work} gives detailed comparisons.

\paragraph{Cross-layer distinction.}
Molecular compilers usually fix the logical CRN/program before physical lowering, while neural compression/search keeps digital operator semantics fixed as networks shrink. Molecularization couples the directions: primitive error changes the student, compiler costs reshape structure, hard commitment creates a recovery problem, and autonomy internalizes scheduling as chemistry. Whole-model selection resolves conflicts between local molecular objectives.

\section{Molecularization}
\label{sec:method}
Molecularization is the learning-aware transformation of a pretrained digital computation into a molecular program whose fidelity, structure, and execution policy are jointly constrained by the target chemistry. Let $f_\theta$ denote a frozen digital teacher and $\tilde f_{\phi,z}$ a molecularized implementation with adaptable parameters $\phi$ and structural gates $z$. At a high level we seek
\begin{equation}
\min_{\phi,z}\; \mathcal{L}_{\mathrm{task}}(\tilde f_{\phi,z})
+\lambda_{\mathrm{fid}}\mathcal{L}_{\mathrm{fid}}(f_\theta,\tilde f_{\phi,z})
\quad\mathrm{s.t.}\quad \mathcal{R}_{\mathrm{mol}}(z)\le B,
\label{eq:main-objective}
\end{equation}
where $\mathcal{R}_{\mathrm{mol}}$ is a compiler-level molecular resource model, not a generic parameter or FLOP count. We retain the surrounding model, replace selected modules, and report whole-model NLL while tracking fidelity and resource changes through molecularization, adaptation, search/selection, commitment/recovery, and autonomous lowering.

\paragraph{What is specific to molecularization?}
The method differs from ordinary compression in four coupled ways. \emph{First}, the substrate changes operator semantics before compression, requiring adaptation even at full budget. \emph{Second}, structure is priced in compiler-level species, reactions, and fuel rather than only parameters or FLOPs. \emph{Third}, hard commitment creates a second function shift and recovery stage. \emph{Fourth}, execution policy is part of the program: one-pot autonomy replaces external sequencing with clock/control chemistry whose resource and robustness costs are explicit. Thus molecularization is learning/compiler co-design, not post-hoc biochemical code generation.

\paragraph{Mechanism-level reference.}
Table~\ref{tab:block-mechanism-main} previews the sequence on an eight-channel SwiGLU block. Molecular retraining cuts substrate-induced relative-$\ell_2$ error by 43.0\%; hard 50\% commitment halves reactions but creates a second fidelity loss; recovery removes most of that loss without restoring channels or reactions. The pretrained studies use the same decomposition.

\begin{table}[t]
\centering
\setlength{\tabcolsep}{5pt}
\caption{Mechanism reference for molecularize--adapt--search--commit--recover. Counts are compiler/model quantities.}
\label{tab:block-mechanism-main}
\begin{tabular}{lrrrr}
\toprule
Stage & Hidden & Rel. $\ell_2$ & Species & Reactions \\
\midrule
Molecularized & 8 & 0.06428 & 96 & 288 \\
Molecular retraining & 8 & 0.03662 & 96 & 288 \\
Soft MAS search & soft & 0.05112 & -- & -- \\
Hard 50\% commitment & 4 & 0.09417 & 56 & 144 \\
Post-commit recovery & 4 & 0.04128 & 56 & 144 \\
\bottomrule
\end{tabular}
\end{table}

\Needspace{5\baselineskip}
\paragraph{1. Molecularized student and substrate adaptation.}
Selected neural operators are replaced by molecularly representable approximations, exposing a substrate mismatch even before any structural compression. We adapt only on a calibration split $\mathcal D_c$ using a mixture of local module fidelity and teacher/task matching,
\begin{equation}
\mathcal L_{\mathrm{adapt}}
=\lambda_{\mathrm{loc}}\mathcal L_{\mathrm{local}}
+\lambda_{\mathrm{CE}}\mathcal L_{\mathrm{CE}}
+\lambda_{\mathrm{KL}}T^2D_{\mathrm{KL}}(p_\theta^{(T)}\|p_\phi^{(T)}).
\label{eq:main-adapt}
\end{equation}
The implementation retains the best calibration state, including the step-zero state, clips gradients, and rolls back destructive updates, isolating substrate loss recoverable before structural compression.

\paragraph{Why adapt before and after commitment?}
Appendix~\ref{app:theory} formalizes an idealized local-to-global argument. If layer $\ell$ incurs molecularization error $\varepsilon_\ell$ and downstream maps are $K_j$-Lipschitz, then
\begin{equation}
\|\tilde f(x)-f(x)\|
\le \sum_{\ell=1}^{L}\varepsilon_\ell\prod_{j=\ell+1}^{L}K_j,
\qquad
|\Delta\ell_{\mathrm{CE}}|\le 2\|\Delta z_{\mathrm{logit}}\|_\infty.
\label{eq:main-error-propagation}
\end{equation}
Thus local primitive error can amplify at the output, while hard commitment can add a fresh term. This motivates pre-search adaptation and post-commit recovery, tested in Tables~\ref{tab:main-adaptation} and~\ref{tab:smollm2-matched-main}.

\paragraph{2. Molecular-resource-aware structural candidates.}
For hidden channel $i$, relaxed gate $z_i\in[0,1]$ carries compiler-estimated marginal costs in species, reactions, fuel, or another resource. A generic resource functional is
\begin{equation}
\mathcal R_{\mathrm{mol}}(z)=\sum_i z_i\big(w_s c_i^{(s)}+w_r c_i^{(r)}+w_f c_i^{(f)}\big).
\label{eq:main-resource}
\end{equation}
MAS optimizes gates for molecular fidelity under budget $B$ while a saliency candidate is built at the same hard budget. For Qwen3, uniform marginal channel costs give MAS a neutral keep-fraction initialization rather than a saliency ranking. MAS is therefore a \emph{candidate generator}, not an assumption that its local objective must dominate whole-model evaluation. Figure~\ref{fig:concept-mas} in Appendix~\ref{app:conceptual-figures} shows broader CRN/DSD motif choices; main experiments restrict search to channel/width.

\paragraph{3. Independent selection without evaluation leakage.}
Calibration $\mathcal D_c$, selection $\mathcal D_s$, and final evaluation $\mathcal D_e$ are disjoint. Candidate parameters and structures may depend on $\mathcal D_c$ only. Once candidates are fully built, the selector chooses
\begin{equation}
k^\star=\arg\min_{k\in\{\mathrm{MAS},\mathrm{saliency}\}}
\operatorname{NLL}(f_k;\mathcal D_s),
\qquad
\text{report }\operatorname{NLL}(f_{k^\star};\mathcal D_e).
\label{eq:main-selector}
\end{equation}
A post-hoc oracle on $\mathcal D_e$ diagnoses regret but never changes candidates; the guard matters most at extreme budgets, where local objectives can mispredict whole-model quality.

\paragraph{Why select only after candidate construction?}
For $K$ fixed candidates and bounded held-out losses, finite-class uniform deviation scales as $\sqrt{\log K/n}$ (Appendix~\ref{app:theory}). Here $K=2$, so $\mathcal D_s$ chooses among preconstructed candidates rather than continuing search. Because causal-LM NLL is unbounded and natural-text samples are dependent, this is motivation rather than a guarantee; the 27/27 WikiText and 6/6 LAMBADA oracle agreements are the empirical checks.

\paragraph{4. Hard commitment and post-commit recovery.}
Relaxed gates are projected to a discrete architecture satisfying the requested budget, causing a discontinuous function shift. We therefore run a short recovery phase with the committed mask fixed; Section~\ref{sec:experiments} shows that recovery becomes increasingly valuable as the budget tightens.

\paragraph{5. Autonomous molecular lowering.}
The committed computation is lowered to a CRN with mass-action dynamics $\dot x=S v(x;k)$. Rather than an external scheduler, one-pot fusion introduces shared reservoirs and molecular clock/control state $q$, making sequencing part of the coupled dynamics. The CRN is then refined toward DSD motifs, physical DNA domains/strands, finite fuel inventories, waste, and leakage. Autonomy and raw reaction count are distinct: internalized scheduling can remove stage boundaries while adding clock/gating chemistry.

\paragraph{Resource-axis discipline.}
A ``budget'' has family-specific semantics: Qwen3 uses retained hidden-channel fraction of selected MLPs, SmolLM2 uses reaction-count fraction, and Mamba reports architecture-specific molecular-resource, latency, and fuel fractions. We never merge them onto one numerical axis. Appendix~\ref{app:method} gives exact formulations, Appendix~\ref{app:theory} the idealized arguments, and Appendix~\ref{app:dna-primer} a CRN/DSD/DNA primer.

\section{Experiments}
\label{sec:experiments}
We organize the evidence around four causal questions. Qwen3~\citep{yang2025qwen3} uses WikiText-2~\citep{merity2017pointer} train/validation/test as calibration/selection/evaluation, with 16/16/256 sequences of 128 tokens (32,768 untouched evaluation tokens) per operating point. The selected-MLP protocol and hyperparameters are frozen across Qwen3-0.6B, 1.7B, and 4B. SmolLM2~\citep{allal2025smollm2} supplies matched-treatment attribution, Mamba~\citep{gu2024mamba} tests architecture transfer, and the autonomy study follows the compiler into CRN/DSD/DNA realization. Appendix~\ref{app:results} gives complete tables, while Appendix~\ref{app:autonomy} gives physical-programming details.

\paragraph{Q1: Does molecularization create a recoverable substrate mismatch?}
Table~\ref{tab:main-adaptation} shows a substantial naive molecularization penalty for every pretrained model and consistent adaptation gains before structural compression. Qwen3 recovers 37.4--79.4\% of that penalty across scales and SmolLM2 recovers 71.5\%, making substrate adaptation a first-class stage.

\begin{table}[t]
\centering
\caption{Pre-compression substrate adaptation. ``Recovered'' is the fraction of the naive molecularization NLL penalty removed by molecular retraining.}
\label{tab:main-adaptation}
\begin{tabular}{lrrrr}
\toprule
Model & Digital & Molecularized & Retrained & Recovered \\
\midrule
SmolLM2-135M & 3.2492 & 4.6043 & 3.6354 & 71.5\% \\
Qwen3-0.6B & 3.2364 & 6.0533 & 4.9989 & 37.4\% \\
Qwen3-1.7B & 2.8791 & 4.4210 & 3.4759 & 61.3\% \\
Qwen3-4B & 2.6846 & 4.4359 & 3.0456 & 79.4\% \\
\bottomrule
\end{tabular}
\end{table}

\paragraph{Q2: Can molecular resources be reduced without treating MAS as an oracle?}
Across 27 Qwen3 model--budget points, the selector matches the post-hoc evaluation oracle with zero observed regret: MAS is selected at 25 points and saliency at the two extreme Qwen3-1.7B budgets where MAS has higher NLL on untouched evaluation. Because all cells share one frozen split, this is a consistency audit rather than 27 independent replications. Table~\ref{tab:selector-main} also shows growing MAS/saliency structural disagreement as budgets tighten. The retained-channel budget applies only to eight MLPs: 50\% retention removes 14.3\%/14.3\%/11.1\% of decoder-MLP hidden-path weights in Qwen3-0.6B/1.7B/4B; even 10\% retention removes 25.7\%/25.7\%/20.0\%. Appendix~\ref{app:results} gives full scope accounting.

\begin{table}[t]
\centering
\caption{Guarded Qwen3 candidate selection across the dense 90--10\% budget sweep. Jaccard reports the MAS/saliency selected-channel overlap at the 90\% and 10\% endpoints.}
\label{tab:selector-main}
\begin{tabular}{lrrrr}
\toprule
Model & Budgets & MAS chosen & Selector=oracle & Jaccard 90\%$\rightarrow$10\% \\
\midrule
Qwen3-0.6B & 9 & 9 & 9/9 & 0.806$\rightarrow$0.061 \\
Qwen3-1.7B & 9 & 7 & 9/9 & 0.808$\rightarrow$0.065 \\
Qwen3-4B   & 9 & 9 & 9/9 & 0.811$\rightarrow$0.132 \\
\bottomrule
\end{tabular}
\end{table}

\begin{figure}[t]
\centering
\begin{tabular}{@{}cc@{}}
\includegraphics[width=0.472\linewidth]{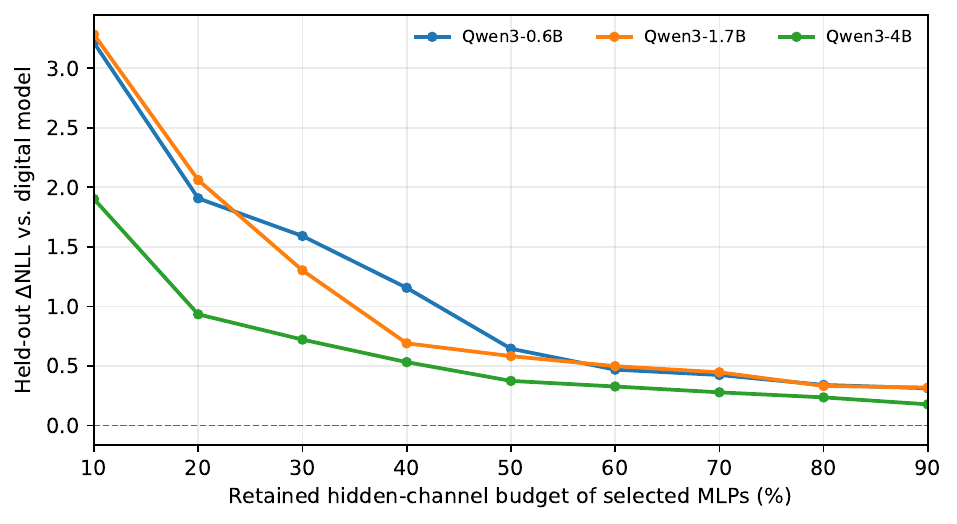} &
\includegraphics[width=0.472\linewidth]{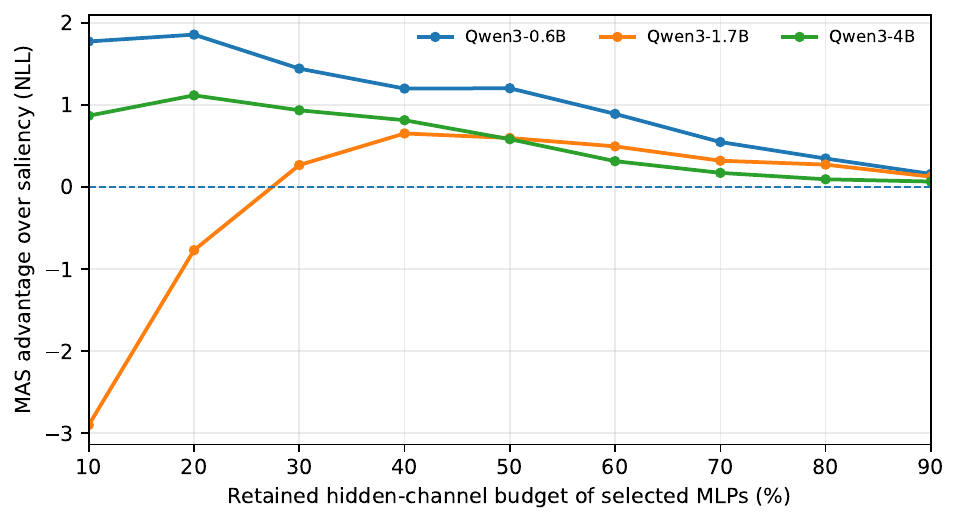} \\
\end{tabular}
\caption{Qwen3 dense selected-MLP budget sweep. \textbf{Left:} guarded held-out NLL degradation. \textbf{Right:} MAS advantage over matched saliency; the Qwen3-1.7B crossover at 20\% and 10\% triggers the independent selector to choose saliency. Budgets are retained hidden-channel fractions of selected MLPs.}
\label{fig:qwen_dense}
\end{figure}

On evaluation-only English LAMBADA~\citep{paperno2016lambada}, the frozen WikiText guard matches the post-hoc oracle in all six 75\% and 50\% operating points without using LAMBADA for training or selection (Table~\ref{tab:lambada-main}); Appendix~\ref{app:qwen-cross-corpus} gives the full protocol and base-model NLLs.

\begin{table}[t]
\centering
\setlength{\tabcolsep}{6pt}
\caption{Evaluation-only LAMBADA candidate-choice transfer. The guard is fixed by WikiText validation before this probe; it chooses MAS in all six cells and matches the post-hoc LAMBADA candidate oracle. Regret is guarded NLL minus the better candidate NLL.}
\label{tab:lambada-main}
\begin{tabular}{lrrrr}
\toprule
Model & Budget & MAS NLL & Saliency NLL & Regret \\
\midrule
Qwen3-0.6B & 75\% & 4.1320 & 5.1156 & 0.0000 \\
Qwen3-0.6B & 50\% & 4.4407 & 6.5955 & 0.0000 \\
Qwen3-1.7B & 75\% & 4.0169 & 4.3915 & 0.0000 \\
Qwen3-1.7B & 50\% & 4.1462 & 4.8115 & 0.0000 \\
Qwen3-4B   & 75\% & 3.7171 & 4.0751 & 0.0000 \\
Qwen3-4B   & 50\% & 3.8291 & 4.8625 & 0.0000 \\
\bottomrule
\end{tabular}
\end{table}

\Needspace{7\baselineskip}
\paragraph{Q3: What happens after hard commitment, and does the principle transfer?}
SmolLM2 separates structural choice from recovery under matched treatment. Recovery gains grow as the reaction budget tightens (0.146/0.301/0.986 NLL at 75/50/25\%). At 50\%, the recovered committed model reaches NLL 4.2927 versus 4.6043 for naive full-resource molecularization, outperforming direct molecularization with half the modeled reactions.

Table~\ref{tab:smollm2-resource-main} makes resources explicit: species fall with retained structure, reactions scale exactly with the budget, and recovered MAS stays below naive full-resource molecularization through 50\%.

\begin{table}[t]
\centering
\setlength{\tabcolsep}{7pt}
\caption{SmolLM2 fidelity/resource trajectory after molecular retraining, structural commitment, and recovery.}
\label{tab:smollm2-resource-main}
\begin{tabular}{rrrr}
\toprule
Reaction budget & Species & Reactions & Final NLL \\
\midrule
100\% & 529,920 & 159,805,440 & 3.6354 \\
75\%  & 414,720 & 119,854,080 & 3.9076 \\
50\%  & 299,520 & 79,902,720  & 4.2927 \\
25\%  & 184,320 & 39,951,360  & 4.9496 \\
\bottomrule
\end{tabular}
\end{table}

With matched retraining/recovery (Table~\ref{tab:smollm2-matched-main}), MAS slightly outperforms saliency at all budgets and beats random/magnitude choices; omitting recovery becomes increasingly costly as commitment tightens.

\begin{table}[t]
\centering
\setlength{\tabcolsep}{5pt}
\caption{SmolLM2 matched-treatment held-out NLL. Random entries are means over three selector seeds; deterministic methods yield one value per operating point. Retrained rows share the same pre-adaptation and post-commit recovery unless noted.}
\label{tab:smollm2-matched-main}
\begin{tabular}{lrrr}
\toprule
Method & 75\% & 50\% & 25\% \\
\midrule
Random pruning only & 6.8510 & 13.7627 & 14.1771 \\
Magnitude pruning only & 15.7682 & 16.4347 & 15.8534 \\
MAS only & 7.6526 & 14.4528 & 16.8426 \\
\midrule
Retrain + random + recovery & 4.2076 & 5.3444 & 10.9607 \\
Retrain + magnitude + recovery & 4.7668 & 5.7284 & 7.9208 \\
Retrain + saliency + recovery & 3.9135 & 4.3325 & 5.1246 \\
Retrain + MAS, no recovery & 4.0535 & 4.5934 & 5.9357 \\
Retrain + MAS + recovery & \textbf{3.9076} & \textbf{4.2927} & \textbf{4.9496} \\
\bottomrule
\end{tabular}
\end{table}

\begin{figure}[t]
\centering
\begin{tabular}{@{}cc@{}}
\includegraphics[width=0.472\linewidth]{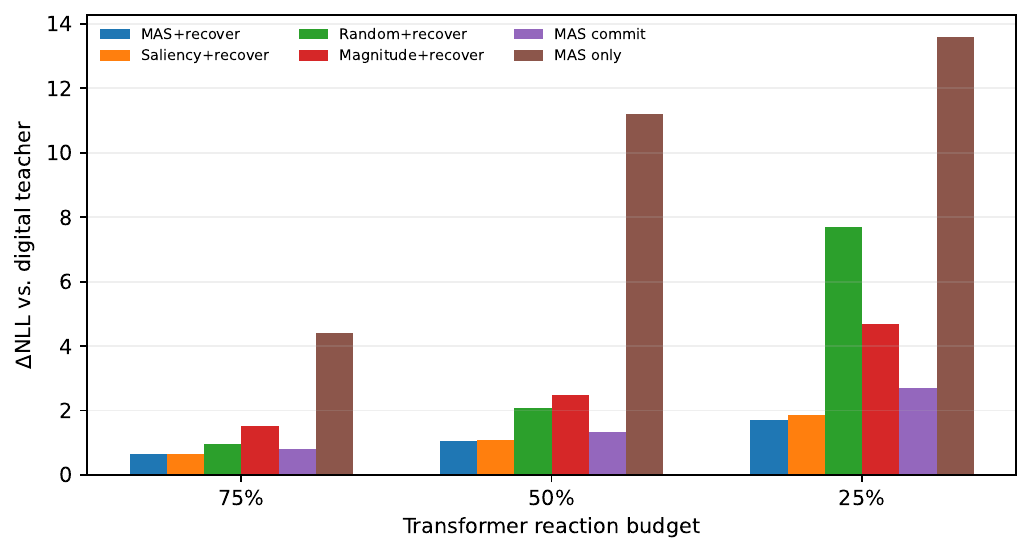} &
\includegraphics[width=0.472\linewidth]{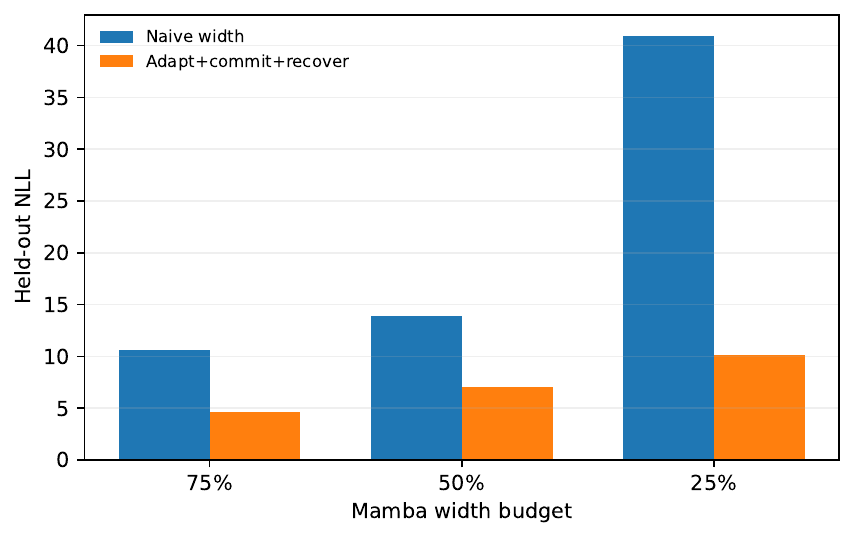} \\
\end{tabular}
\caption{Causal attribution and architecture transfer. \textbf{Left:} SmolLM2 matched-budget attribution; recovery matters increasingly at tight budgets. \textbf{Right:} naive Mamba width truncation versus adapt--commit--recover at the same committed widths.}
\label{fig:attribution-transfer}
\end{figure}

On Mamba, adaptation plus recovery cuts NLL at 75/50/25\% width from 10.59/13.92/40.90 to 4.60/7.05/10.10 at unchanged committed resource fractions (Figure~\ref{fig:attribution-transfer}). Adding rank compression lowers modeled molecular/latency/fuel fractions further but raises NLL (Table~\ref{tab:mamba-resource-main}).

\begin{table}[t]
\centering
\setlength{\tabcolsep}{5pt}
\caption{Adapted Mamba fidelity/resource trade-off after post-commit recovery. Molecular, latency, and fuel quantities are fractions of the uncompressed Mamba reference and are not numerically comparable to Qwen3 budgets. Full naive/adapted results are in Appendix~\ref{app:results}.}
\label{tab:mamba-resource-main}
\begin{tabular}{llrrrr}
\toprule
Structure & Budget & NLL & Molecular & Latency & Fuel \\
\midrule
Width & 75\% & 4.5999 & 0.7875 & 0.8875 & 0.7786 \\
Width & 50\% & 7.0477 & 0.5250 & 0.7750 & 0.5132 \\
Width & 25\% & 10.1029 & 0.2625 & 0.6625 & 0.2536 \\
Width+rank & 75\% & 6.1340 & 0.5858 & 0.8098 & 0.5746 \\
Width+rank & 50\% & 9.1851 & 0.3410 & 0.6394 & 0.3287 \\
Width+rank & 25\% & 31.8185 & 0.1458 & 0.4886 & 0.1383 \\
\bottomrule
\end{tabular}
\end{table}

\paragraph{Architecture-transfer check.}
Mamba's digital teacher has NLL 3.40430; a shape-preserving reload matches within $2.5\times10^{-5}$ NLL of the digital teacher, ruling out checkpoint reconstruction as the compression gap. At 50\% width, the adapted model reaches NLL 7.0477 at molecular/latency/fuel fractions 0.525/0.775/0.513; width+rank reaches 0.341/0.639/0.329 at NLL 9.1851, making the additional resource--fidelity trade-off explicit.

\paragraph{Cross-family takeaway.}
The transferable result is stage ordering, not a common resource axis: Transformer and Mamba both benefit from adaptation before hard structural change and recovery afterward, while compiler costs remain architecture-specific. We therefore compare fidelity changes within each family rather than directly comparing resource fractions across families.

\Needspace{5\baselineskip}
\paragraph{Compiler resources are not parameter sparsity.}
At 50\% Mamba width, width-only retains 0.6496 of parameters but 0.5250 of modeled molecular resources; width+rank retains 0.5865 of parameters but only 0.3410 of modeled molecular resources. This divergence is why the structural objective uses compiler costs rather than parameter count; complete resource accounting is in Appendix~\ref{app:results}.

\Needspace{11\baselineskip}
\paragraph{Q4: What does autonomous molecular execution add---and cost?}
Commitment halves SwiGLU hidden width and payload reactions; recovery repairs much of the fidelity loss, while one-pot lowering removes four external stage boundaries but adds clock/gating reactions.

\begin{table}[t]
\centering
\caption{SwiGLU resource trajectory. Commitment reduces payload chemistry; autonomous fusion adds explicit clock/control chemistry while removing external scheduling boundaries.}
\label{tab:swiglu-main}
\begin{tabular}{lrrrrr}
\toprule
Representation & Hidden & Species & Reactions & Programs & Ext.\ bound. \\
\midrule
Uncompressed molecular & 8 & 96 & 288 & 5 stages & 4 \\
50\% committed & 4 & 56 & 144 & 5 stages & 4 \\
Autonomous one-pot & 4 & 64 & 488 & 1 & 0 \\
\bottomrule
\end{tabular}
\end{table}

\begin{table}[t]
\centering
\caption{Sequence-resolved clock progression. Generic replenishment retains fuel but does not sustain oscillation; the catalytic topology changes the modeled dynamical regime.}
\label{tab:clock-main}
\begin{tabular}{lrrrrr}
\toprule
Design & Cycles & Sust. & Phase mass & Fuel ret. & Leak sink \\
\midrule
Finite DSD clock & 0.00339 & 0 & 0.0607 & -- & 0.3901 \\
Generic regeneration & 0.02284 & 0 & 0.0042 & 0.8286 & 0.5167 \\
Catalytic oscillator & 5.91868 & 5 & 0.9775 & 0.6246 & 0.0567 \\
\bottomrule
\end{tabular}
\end{table}

\begin{figure}[t]
\centering
\includegraphics[width=0.80\linewidth]{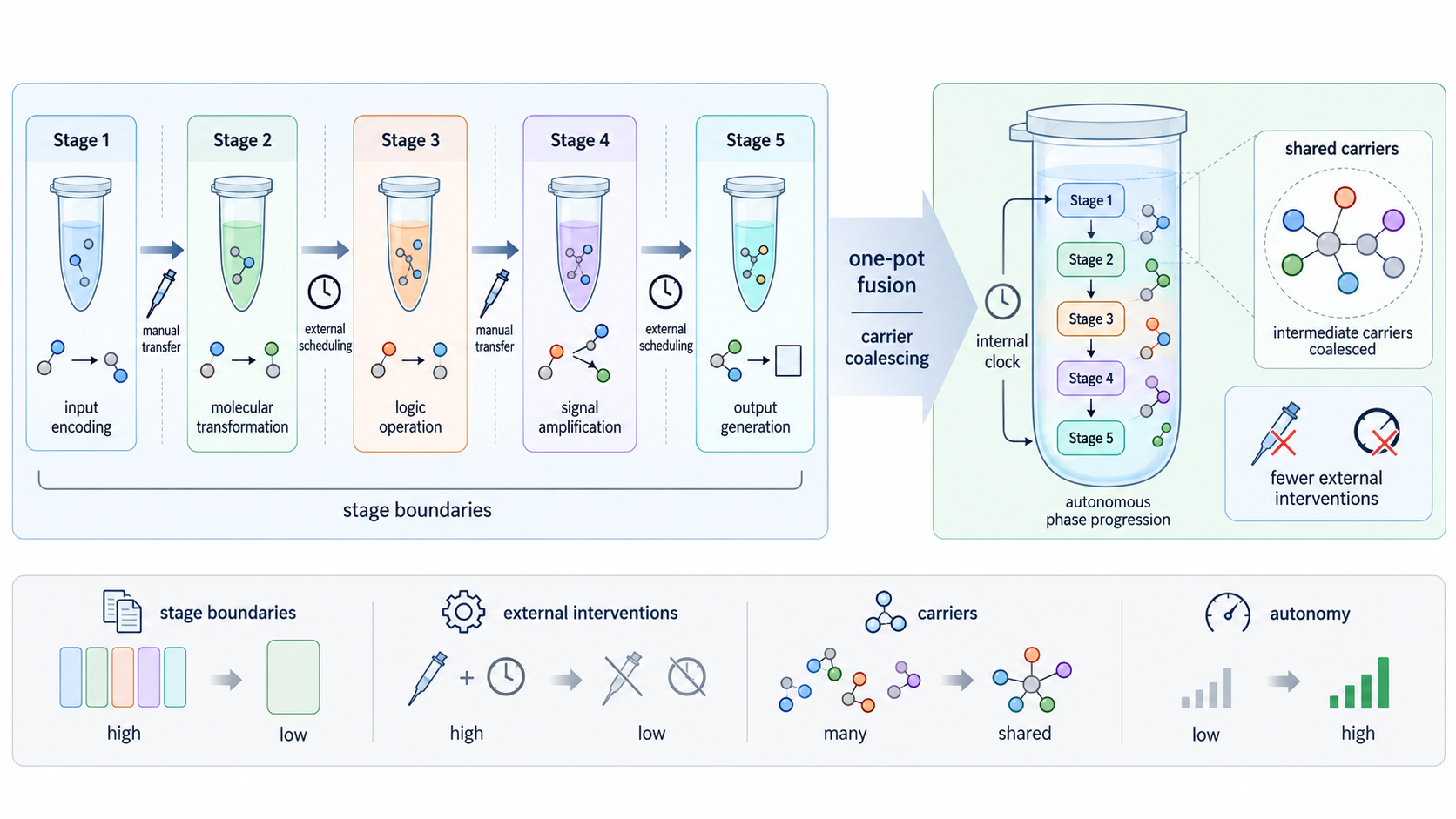}
\caption{Externally staged execution versus autonomous one-pot fusion. Autonomy internalizes sequencing and can add clock/gating chemistry rather than monotonically reducing raw reaction count.}
\label{fig:onepot-main}
\end{figure}

Beyond Table~\ref{tab:swiglu-main}, compiler/model evidence gives 7\,$\rightarrow$\,1 staged-to-one-pot Mamba execution and 3\,$\rightarrow$\,1 graph fusion. The DNA realization has 36 domains, 198 strands, 36 complexes, and nine motif families; 23 of 24 bounded catalytic perturbations pass. Evidence spans compiler/model counts, sequence-resolved mass-action dynamics, and sequence realization. Table~\ref{tab:clock-redesign-main} adds a bounded cycle/leak redesign; Appendix~\ref{app:autonomy} gives complete physicalization statistics.

\begin{table}[t]
\centering
\setlength{\tabcolsep}{7pt}
\caption{Evidence-conditioned catalytic redesign under its bounded perturbation set. The selected redesign improves the conservative cycle/leak trade-off without materially changing the fuel reserve; percentiles summarize deterministic perturbations, not confidence intervals.}
\label{tab:clock-redesign-main}
\begin{tabular}{lrrr}
\toprule
Design & Cycles 5th pct. & Fuel 5th pct. & Leak 95th pct. \\
\midrule
Baseline catalytic & 4.9215 & 0.5348 & 0.07835 \\
Selected redesign & 5.2717 & 0.5326 & 0.04654 \\
\bottomrule
\end{tabular}
\end{table}

\Needspace{12\baselineskip}
\section{Discussion and Limitations}
\label{sec:discussion}
The experiments support a cross-layer pipeline, not a universal structural winner. MAS is a candidate generator: saliency wins at the two tightest Qwen3-1.7B budgets, making independent whole-model selection part of the method. The evaluation-only LAMBADA probe supports frozen candidate-choice transfer to one additional English corpus, not broad task or domain generalization. Post-commit recovery addresses the separate function shift caused by discrete commitment.

\paragraph{Design lesson.} The evidence separates three failure modes: substrate mismatch before compression, candidate misranking during structural search, and function shift after hard commitment. They call for different controls---adaptation, held-out selection, and recovery---while autonomous lowering introduces a fourth axis, control chemistry. This separation is what distinguishes molecularization from one-shot pruning or post-hoc compilation.

Resource semantics remain architecture- and compiler-specific: Qwen3 budgets cover eight selected MLPs, SmolLM2 and Mamba use different compiler axes, and one-pot autonomy adds explicit control chemistry. Appendix~\ref{app:limitations} consolidates the corresponding scope, transfer, and physical-evidence boundaries.

\Needspace{15\baselineskip}
\section{Conclusion}
Molecularization treats molecular deployment as joint learning and compilation rather than fixed-network translation. Across Transformer and Mamba studies, substrate adaptation repairs pre-compression mismatch, compiler-aware candidates expose molecular resource trade-offs, independent selection guards against structural-objective failures, and post-commit recovery repairs discrete commitment. Autonomous lowering shows that removing external sequencing introduces control chemistry with fuel and leak costs while providing a sequence-resolved route toward physical realization. Together, these results define a path toward molecular programs jointly optimized for task fidelity, physical resources, and autonomy.

\subsection*{AI use statement}
OpenAI ChatGPT assisted software implementation, debugging, experiment orchestration, literature search, plotting-code drafting, and manuscript editing. The authors reviewed all AI-assisted text and citations, executed and tested AI-assisted code, and take responsibility for the final manuscript and reported results. Figures~1, 4, 6, and~7 are conceptual illustrations generated with OpenAI ChatGPT's image-generation capability under author direction and curation; quantitative figures are generated from recorded experiment outputs. All experiments reported in this work were conducted by the authors, primarily using NVIDIA A40 GPUs.

\bibliography{references}
\bibliographystyle{iclr2027_conference}

\appendix
\section{Detailed Related Work}
\label{app:related-work}
\subsection{Chemical reaction networks as programs}
A foundational abstraction in molecular programming is to treat concentrations as state variables and chemical reactions as an executable language. Soloveichik, Seelig, and Winfree showed that DNA strand-displacement systems can approximate arbitrary coupled CRN kinetics~\citep{soloveichik2010dna}. This result provides a bridge from formal mass-action models to sequence-addressable molecular implementations. Chen et al.\ subsequently demonstrated programmable DNA chemical controllers derived from formal CRNs, including an analog consensus algorithm~\citep{chen2013controllers}. CRN++ approaches the problem from the language side, compiling imperative-style programs into deterministic mass-action reaction networks~\citep{vasic2018crnpp}.

Our approach shares the idea that CRNs are an intermediate representation, but its source program is a pretrained AI module. This changes the optimization problem. A neural compiler must preserve task behavior under approximation, allocate structure under molecular resource budgets, and decide where adaptation is preferable to faithful digital emulation. We therefore place a differentiable learning loop above the CRN/DSD compiler rather than treating CRN synthesis as the terminal step.

\subsection{DNA strand displacement and design toolchains}
Toehold-mediated strand displacement provides a tunable primitive for enzyme-free molecular circuits; toehold exchange enables reversible reactions and broad kinetic control~\citep{zhang2009toehold}. Qian and Winfree scaled seesaw strand-displacement logic to multilayer digital circuits and introduced an abstraction hierarchy with automated compilation~\citep{qian2011digital}. Visual DSD provides a language and analysis environment supporting deterministic/stochastic simulation and formal state-space construction~\citep{lakin2011visual}. These works motivate our explicit separation between CRN semantics, DSD lowering, domain/sequence realization, and kinetic evidence.

A key distinction is the level of physical validation. Moving from a CRN/DSD program toward physical operation additionally requires sequence assignment, unwanted-interaction control, finite inventories, leak management, kinetic calibration, and autonomous regeneration. We therefore record these layers separately rather than collapsing them into a binary notion of ``molecularly executable.''

\subsection{Autonomous molecular dynamics}
Srinivas et al.\ demonstrated an enzyme-free DNA oscillator generated from a CRN-level dynamical specification, showing that programmable DSD can support autonomous nonlinear dynamics~\citep{srinivas2017enzymefree}. Their work is especially relevant to our one-pot objective: autonomous execution requires more than combinational signal propagation because state, fuel, restoration, and timing must coexist in one chemical environment. Our clock studies follow a failure-driven co-design path---generic finite-resource realizations do not sustain cycles, whereas an oscillator-specific catalytic topology does so in the sequence-aware model. This complements the experimental oscillator demonstration of Srinivas et al. while focusing here on compiler and sequence-resolved modeling evidence.

\subsection{Molecular neural networks and classifiers}
Qian, Winfree, and Bruck implemented neural-network computations with DSD cascades, including associative memory and linear-threshold circuits~\citep{qian2011neural}. Cherry and Qian substantially scaled molecular pattern classification using winner-take-all DNA networks, experimentally recognizing noisy 100-bit patterns~\citep{cherry2018wta}. Reviews such as Kieffer et al.\ survey the broader landscape of molecular classification and diagnostic computation~\citep{kieffer2023classification}. These systems demonstrate that molecular substrates can implement nontrivial inference, but they generally design the molecular computation directly. We instead ask how an already-trained modern neural network should be transformed when the target substrate is molecular and non-ideal.

\subsection{Distillation and adaptation to constrained students}
Knowledge distillation transfers functional behavior from a teacher to a constrained student~\citep{hinton2015distill}. Here, the ``student'' differs not simply in width or depth but in its primitive semantics: nonlinearities, resource constraints, and autonomous execution are changed by physicalization. Distillation is therefore used as substrate adaptation before and after discrete structural commitment. The post-commit step is analogous in spirit to fine-tuning after pruning, but its purpose is specifically to recover from an discrete molecular architecture choice.

\subsection{Differentiable architecture search and structured pruning}
DARTS relaxes discrete architecture choices into continuously optimized variables~\citep{liu2019darts}. Network slimming learns channel-level sparsity and then prunes channels~\citep{liu2017slimming}; Taylor-criterion pruning estimates a unit's effect on loss to guide structural removal~\citep{molchanov2019importance}. These methods optimize digital deployment metrics or architecture quality. Our method reuses differentiable gates but attaches them to molecular compiler costs, allowing a selected hidden channel to contribute explicit species/reaction/resource cost.

At LLM scale, SparseGPT demonstrates accurate one-shot pruning with second-order reconstruction~\citep{frantar2023sparsegpt}, while Wanda uses weight magnitude modulated by input activations~\citep{sun2023wanda}. These methods motivate strong magnitude/activation baselines, but they target weight sparsity rather than a molecularly realizable hidden-channel architecture. Our dense sweep shows that the resource-aware MAS candidate is usually preferred, but also that an independent selector should remain free to choose a simpler saliency candidate under extreme compression.

\subsection{Modern neural blocks}
Our Transformer experiments focus on gated MLPs related to GLU/SwiGLU variants~\citep{shazeer2020glu} in Qwen3-scale pretrained language models~\citep{yang2025qwen3}. Our architecture-transfer experiments additionally target Mamba selective state-space models~\citep{gu2024mamba}. These blocks are useful stress tests because they expose different state and gating structures while remaining central to current sequence modeling.

\subsection{Closest conceptual distinction}
The closest ingredients to our approach exist separately: molecular languages compile CRNs to DNA, molecular neural circuits implement hand-designed inference, distillation adapts constrained students, NAS differentiates architectural choices, and pruning removes digital parameters or channels. The distinguishing objective here is the joint path from a pretrained modern neural operator to a \emph{molecular-resource-aware, discrete, and autonomously executable program}, with learning before commitment, compiler-derived resource terms during search, independent whole-model candidate selection, and explicit separation among CRN semantics, DSD/DNA realization, external software verification, and physical validation.

\section{Why Molecular Programs May Matter for Future AI}
\label{app:motivation}

This section gives the longer-horizon motivation for molecular programs by identifying physical properties that make molecular computation scientifically interesting, including prospective physical energy efficiency, the regimes in which those properties could matter, and the bottlenecks that must be solved before they become system-level advantages. Recent reviews emphasize chemical parallelism, molecular-scale information density, and the potential for low-energy operation as recurring motivations for DNA computation, while also stressing substantial challenges in kinetics, synthesis, readout, and reliability~\citep{xu2025dnacomputing}. Classical DSD work demonstrates that nontrivial logic, neural computation, feedback control, and autonomous dynamics can be programmed with nucleic-acid reactions~\citep{qian2011digital,qian2011neural,chen2013controllers,srinivas2017enzymefree}.

\subsection{Native concurrency rather than an instruction stream}
A well-mixed CRN does not execute reactions through a global program counter. For reaction $r$ with mass-action rate $v_r(x)$, every enabled channel contributes simultaneously to
\begin{equation}
\dot x = \sum_{r=1}^{R} s_r v_r(x),
\end{equation}
where $s_r$ is the stoichiometric update vector. In the stochastic description, the next event is drawn from all enabled reaction propensities, with total event rate equal to their sum~\citep{gillespie1977exact}. This physical concurrency is attractive for workloads that can be expressed as many local interactions, reductions, associative updates, or population-level inference. It should not be confused with a guaranteed wall-clock speedup: reaction constants, diffusion, concentration, signal restoration, and the depth of a reaction cascade still determine latency. Qian and Winfree's multilayer DSD circuits, for example, demonstrated scalable composition but retained propagation delay across circuit depth~\citep{qian2011digital}.

\subsection{State and computation are physically co-located}
In a molecular program, concentrations and molecular complexes are both \emph{state} and the substrates on which computation acts. There is no conceptual separation analogous to fetching a tensor from DRAM, moving it through an arithmetic unit, and writing it back. This creates an in-memory-computing-like opportunity: information can remain encoded in molecular populations while reactions transform it locally. DNA additionally offers extremely dense molecular information storage~\citep{xu2025dnacomputing}. However, storage density is not the same as computational density. A realizable DSD gate may require auxiliary strands, fuels, waste products, separators, and sequence-orthogonality margin, so practical compute density must be evaluated at the compiled circuit level rather than inferred from bits per nucleotide.

\subsection{Chemical free energy as a computing resource}
Toehold-mediated strand displacement can proceed spontaneously under designed free-energy gradients, and enzyme-free circuits can run without an electronic clock driving every logical transition~\citep{zhang2009toehold,srinivas2017enzymefree}. This creates plausible routes to chemically powered computation, computation with a low electronic duty cycle, or embedded computation in environments where chemical free energy is already available. A useful bookkeeping abstraction is
\begin{equation}
W_{\mathrm{chem}} \approx \sum_r N_r^{\mathrm{fuel}}\,\Delta\mu_r,
\label{eq:motivation-chemical-work}
\end{equation}
where $N_r^{\mathrm{fuel}}$ is the number of fuel-consumption events associated with reaction family $r$ and $\Delta\mu_r$ is the corresponding chemical-potential drop. Equation~\ref{eq:motivation-chemical-work} is not an end-to-end energy model: synthesis, purification, thermal control, sensing, readout, regeneration, and waste handling can dominate a practical system. Landauer's bound constrains logically irreversible information erasure in any physical computer~\citep{landauer1961irreversibility}, but it does not imply that present DNA circuits operate near that limit or outperform electronics. This is why the main paper reports fuel and resource proxies separately from physical energy and makes no joule-level efficiency claim.

\subsection{Volume, molecule count, and stochasticity create a scaling tradeoff}
For concentration $c_i$ in reaction volume $V$, the expected molecule count is
\begin{equation}
N_i = c_i V N_A,
\label{eq:motivation-molecule-count}
\end{equation}
where $N_A$ is Avogadro's constant. At fixed concentrations, deterministic mass-action equations are invariant to a uniform change in volume, but absolute molecule count and fuel inventory scale linearly with $V$. Under an ideal Poisson counting approximation,
\begin{equation}
\frac{\sigma_{N_i}}{\mathbb E[N_i]} \approx \frac{1}{\sqrt{N_i}}
= \frac{1}{\sqrt{c_i V N_A}}.
\label{eq:motivation-shot-noise}
\end{equation}
Thus miniaturization can reduce absolute material/fuel use while increasing intrinsic stochastic fluctuations. Conversely, larger volumes can suppress relative copy-number noise but consume more molecules and may aggravate mixing and transport. This simple relation illustrates why molecularized AI has a physical scaling axis absent from conventional parameter-count analysis.

\subsection{Autonomy and direct biochemical interfaces}
Molecular programs can sense and transform molecular inputs without first digitizing them. Programmable DNA controllers and classifiers provide examples in which chemical signals are directly coupled to downstream molecular decisions~\citep{chen2013controllers,kieffer2023classification}. Autonomous clocks and dynamical systems further show that sequencing and feedback can be embedded into the chemistry itself~\citep{srinivas2017enzymefree}. For future AI systems, this suggests application niches in biochemical sensing, smart diagnostics, responsive materials, closed-loop therapeutics, and hybrid electronic--molecular systems where the cost of converting every molecular event into a digital signal would be undesirable. These are prospective application classes, not capabilities demonstrated by the present language-model experiments.

\subsection{Why scaling is difficult}
The same properties that make molecular programs attractive also create difficult scaling limits:
\begin{itemize}
    \item \textbf{Sequence orthogonality and crosstalk.} More logical signals require more domains whose unintended interactions remain sufficiently weak.
    \item \textbf{Leak and error accumulation.} Small off-pathway rates can integrate over long autonomous executions, especially when catalytic amplification is present.
    \item \textbf{Kinetic depth.} Molecular reactions can be highly concurrent, but long dependency chains still incur sequential propagation delay.
    \item \textbf{Fuel, waste, and regeneration.} Autonomous programs consume chemical free energy and accumulate products; sustained operation requires explicit resource and reset strategies.
    \item \textbf{Stochasticity and transport.} Low-copy-number fluctuations, diffusion, and imperfect mixing become important as volumes shrink or spatial organization grows.
    \item \textbf{Synthesis, initialization, and readout.} End-to-end cost includes preparing many species at controlled concentrations and observing outputs, not just the in-solution reaction energy.
\end{itemize}
These limits motivate hierarchical compilation, shared-carrier/fuel design, spatial organization, better sequence-level kinetic models, and hybrid digital--molecular control rather than a simple claim that molecular hardware should replace digital accelerators.

\subsection{Why these opportunities motivate molecularization}
The potential advantages above are useful only if the neural computation can change to match the substrate. A digital model optimized purely for FLOPs or parameters may compile into a chemically expensive network with excessive species, reactions, fuel, leakage, or scheduling overhead. Molecularization therefore treats task fidelity, compiler resources, and autonomous execution as coupled design variables. The main paper's resource-aware search, post-commit recovery, selector guard, and one-pot lowering are intended as first steps toward this cross-layer objective, not as proof that the long-horizon advantages have already been realized experimentally.

\section{Fundamentals of Molecular and DNA Programming}
\label{app:dna-primer}
This appendix gives a self-contained overview of the fundamentals needed to read the molecular-programming portions of the paper: chemical reaction networks (CRNs), mass-action kinetics, concentration encodings, and DNA strand displacement (DSD). The examples are intentionally schematic: they explain the programming model and mass-action equations used throughout the paper, while the molecularization pipeline may realize the same logical operation using a more detailed elementary CRN and a larger set of DSD gate, fuel, and waste species.

\subsection{Concentrations as variables and reactions as instructions}
A CRN represents program state by nonnegative molecular concentrations. If species $X$ has concentration $x(t)=[X](t)$, then a reaction changes $x(t)$ continuously in time. A general reaction $r$ is written
\begin{equation}
\sum_i \nu^-_{ir} X_i \xrightarrow{k_r} \sum_i \nu^+_{ir} X_i,
\label{eq:primer-general-reaction}
\end{equation}
where $\nu^-_{ir}$ and $\nu^+_{ir}$ are reactant and product stoichiometries and $k_r$ is the reaction-rate constant. Under deterministic well-mixed mass-action kinetics,
\begin{equation}
v_r(x)=k_r\prod_i x_i^{\nu^-_{ir}},
\qquad
\dot{x}=S\,v(x),
\qquad
S_{ir}=\nu^+_{ir}-\nu^-_{ir}.
\label{eq:primer-mass-action}
\end{equation}
Thus the ``program'' is a set of reactions, while the numerical execution is the coupled ordinary differential equation (ODE) induced by their stoichiometry and rates. Unimolecular rate constants have units of inverse time; bimolecular rate constants have concentration$^{-1}$ time$^{-1}$. We use this CRN level as an intermediate representation before progressively more physical DSD/DNA realization.

\subsection{Small computing primitives from mass-action kinetics}
Table~\ref{tab:primer-primitives} shows several elementary motifs. These are not claimed to be unique or optimal DNA implementations; they provide intuition for how computation emerges from reaction dynamics.

\begin{table}[t]
\centering
\caption{Illustrative CRN computing primitives. $x=[X]$, $y=[Y]$, and so on. Reactions that create an output in a logical CRN consume gate/fuel molecules after DSD realization even when that fuel is omitted from compact notation.}
\label{tab:primer-primitives}
\begin{tabular}{@{}p{0.16\linewidth}p{0.37\linewidth}p{0.39\linewidth}@{}}
\toprule
Primitive & Reaction and mass-action equation & Computing interpretation \\
\midrule
Decay / cleanup
& $X \xrightarrow{k} \varnothing$, $\dot{x}=-kx$
& Exponential relaxation, forgetting, or cleanup. \\
\addlinespace
Transfer
& $X \xrightarrow{k} Y$, $\dot{x}=-kx$, $\dot{y}=kx$
& Moves a concentration-encoded value into another species. \\
\addlinespace
Catalytic production
& $X+F \xrightarrow{k} X+Y$, $\dot{y}=kxf$, $\dot{f}=-kxf$
& Preserves input $X$ while finite fuel $F$ is converted into output $Y$. \\
\addlinespace
Coincidence / AND-like
& $X+Y \xrightarrow{k} Z$, $\dot{z}=kxy$
& Output appears only when both inputs are present; production is multiplicative in concentration. \\
\addlinespace
Annihilation
& $X^+ + X^- \xrightarrow{k} W$, $\dot{x}^+=\dot{x}^-=-k x^+x^-$
& Removes equal positive/negative common mode while preserving the signed difference. \\
\addlinespace
Thresholding
& $X+T \xrightarrow{k} W$, $\dot{x}=\dot{t}=-kxt$
& Finite $T$ removes input stoichiometrically; ideal completion leaves approximately $\max(x_0-t_0,0)$. \\
\bottomrule
\end{tabular}
\end{table}

The first two examples have closed-form solutions. For decay, $x(t)=x_0e^{-kt}$. For transfer with $y(0)=0$, $y(t)=x_0(1-e^{-kt})$, so the input amount is progressively moved to the output. The bimolecular reaction $X+Y\rightarrow Z$ instead has instantaneous rate $kxy$: doubling either input doubles the production rate, which makes bimolecular chemistry a natural source of multiplicative or coincidence-sensitive interactions.

\subsection{Simulated mass-action trajectories of representative primitives}
\begin{figure*}[t]
\centering
\includegraphics[width=0.98\textwidth]{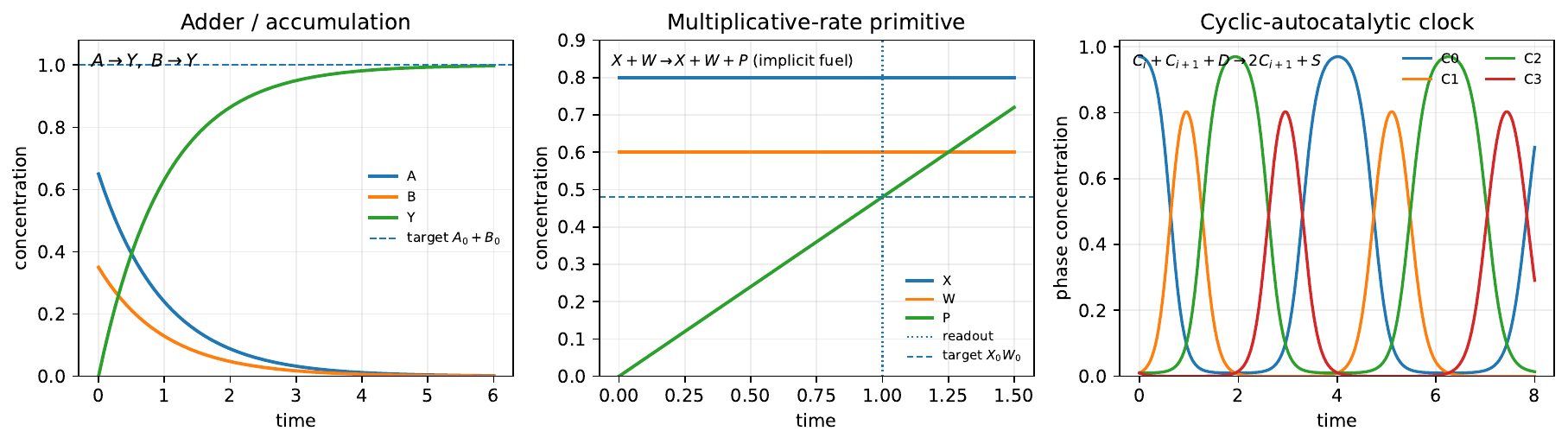}
\caption{Deterministic mass-action trajectories for three explicit CRN computing motifs. \textbf{Left:} two transfer reactions consume $A$ and $B$ while the shared output $Y$ approaches $A_0+B_0$. \textbf{Center:} a logical catalytic production motif has rate $\dot P=kXW$; at the marked unit-time readout with $k=1$, $P=X_0W_0$. \textbf{Right:} a finite-drive cyclic-autocatalytic clock produces sequential phase peaks. The trajectories are generated by numerical integration of the displayed CRNs with the parameters stated in the text.}
\label{fig:primer-crn-trajectories}
\end{figure*}

Figure~\ref{fig:primer-crn-trajectories} makes the dynamics concrete by integrating Equation~\ref{eq:primer-mass-action} for three explicit CRNs. These deterministic ODE simulations use normalized concentrations and time for visualization, with pedagogical rate constants chosen to expose the motif dynamics.

\paragraph{Adder by convergent transfer.}
We use two parallel transfer reactions,
\begin{equation}
A\xrightarrow{k}Y,\qquad B\xrightarrow{k}Y.
\end{equation}
For equal rate constant $k$ and $Y(0)=0$,
\begin{equation}
Y(t)=(A_0+B_0)(1-e^{-kt}),
\end{equation}
so the output asymptotically approaches the sum of the two initial input amounts. The plotted example uses $A_0=0.65$, $B_0=0.35$, and $k=1$.

\paragraph{Time-windowed multiplicative readout.}
To expose the multiplicative factor in mass action directly, we use the compact logical reaction
\begin{equation}
X+W\xrightarrow{k}X+W+P.
\label{eq:primer-multiplier-logical}
\end{equation}
Here $X$ and $W$ act catalytically, so $\dot P=kXW$. With constant $X=X_0$, $W=W_0$, $P(0)=0$, and a fixed readout time $T$, one obtains $P(T)=kTX_0W_0$. The plot sets $k=T=1$, $X_0=0.8$, and $W_0=0.6$, hence $P(T)=0.48=X_0W_0$. Equation~\ref{eq:primer-multiplier-logical} is a logical CRN shorthand: a physical DSD realization must supply gate/fuel molecules for production of $P$, as discussed below.

\paragraph{Cyclic-autocatalytic clock.}
For four phases with cyclic index $i\in\{0,1,2,3\}$, the illustrative driven clock uses
\begin{equation}
C_i+C_{i+1}+D\xrightarrow{k}2C_{i+1}+S,
\qquad i+1\;\mathrm{mod}\;4,
\label{eq:primer-clock-crn}
\end{equation}
where $D$ is finite drive and $S$ is spent carrier. The phase dynamics satisfy
\begin{equation}
\dot c_i = kd\,c_i(c_{i-1}-c_{i+1}),
\qquad
\dot d=-k d\sum_i c_i c_{i+1}.
\end{equation}
Starting from one dominant phase and three small seeds produces successive phase takeovers while drive is consumed. The plotted example uses $(c_0,c_1,c_2,c_3)=(0.97,0.01,0.01,0.01)$, $d_0=30$, and $k=0.25$. This is the forward-driven idealization of the cyclic-autocatalytic clock family used by the molecularization pipeline; it is distinct from the more detailed sequence-resolved oscillator study in Appendix~\ref{app:autonomy}.

\paragraph{Positive weighted accumulation.}
A simple logical linear-combination motif uses parallel catalytic branches,
\begin{equation}
X_i+F_i \xrightarrow{k_i} X_i+Y,
\qquad
\dot y=\sum_i k_i [X_i][F_i].
\label{eq:primer-weighted-sum}
\end{equation}
Over a controlled time window, approximately buffered fuel/gate concentrations turn $k_i[F_i]$ into an effective nonnegative weight. A physical DSD implementation makes the required gates, fuels, and waste explicit rather than assuming a free source of $Y$.

\paragraph{Signed values with dual rails.}
Because concentrations cannot be negative, a signed scalar is commonly encoded by two nonnegative species,
\begin{equation}
x \equiv [X^+]-[X^-].
\label{eq:primer-dual-rail}
\end{equation}
Positive contributions are routed to the matching rail and negative contributions to the opposite rail. The annihilation motif in Table~\ref{tab:primer-primitives} reduces simultaneous occupancy of both rails without changing their difference, because both concentrations decrease by exactly the same amount. This representation lets molecular programs express signed linear algebra while preserving nonnegative physical concentrations.

\subsection{From a logical CRN to DNA strand displacement}
DNA strand displacement provides a programmable way to implement CRN-like transformations using designed DNA strands and complexes~\citep{zhang2009toehold,soloveichik2010dna,qian2011digital,chen2013controllers}. A signal strand first binds through a short exposed \emph{toehold}; subsequent branch migration replaces an incumbent strand and releases an output. Sequence domains determine which signals can interact, while toehold choice and gate design influence kinetic rates and leakage.

A useful conceptual picture is
\begin{equation}
\text{input signal} + \text{gate/fuel complex}
\;\longrightarrow\;
\text{output signal} + \text{waste},
\end{equation}
with a cascade of such gates implementing the logical CRN\@. General CRN-to-DSD constructions show that broad classes of formal reaction networks can be systematically compiled into strand-displacement systems~\citep{soloveichik2010dna,chen2013controllers}. In a physical design, one logical reaction may therefore expand into several DNA species and elementary displacement steps.

\subsection{Concrete sequence-resolved strand examples}
The abstract domain notation above eventually becomes literal nucleotide sequences. To make that step concrete, Table~\ref{tab:primer-sequence-domains} gives a small subset of the sequence-resolved autonomous-clock design used in our physicalization study. These sequences are \emph{compiler/model design outputs}. We rename the domains descriptively here and omit repository-local identifiers; Appendix~\ref{app:limitations} gives the physical-validation boundary.

\begin{table}[H]
\centering
\caption{Example DNA domains from the sequence-resolved realization. Toeholds are 6 nt and identity/branch-migration domains are 15 nt in this design.}
\label{tab:primer-sequence-domains}
\begin{tabular}{@{}lll@{}}
\toprule
Role & Domain & 5$'$--3$'$ sequence \\
\midrule
Phase-0 signal toehold & $t_0$ & \texttt{GTCAAG} \\
Phase-0 identity & $x_0$ & \texttt{CAGCACAGAAGTTAC} \\
Phase-1 signal toehold & $t_1$ & \texttt{GGTATG} \\
Phase-1 identity & $x_1$ & \texttt{CTTCAGGCAATAGCA} \\
Drive-signal toehold & $t_d$ & \texttt{CGAAGT} \\
Drive identity & $d$ & \texttt{CCCATCAATCGTCAG} \\
Spent-signal toehold & $t_w$ & \texttt{GAAAGT} \\
Spent-signal identity & $x_w$ & \texttt{TGAGGAAGCGTTGCT} \\
Forward-reaction toehold & $\tau_{01}$ & \texttt{CAGAGA} \\
Forward branch-migration & $b_{01}$ & \texttt{GGTATGTTGGCTGTA} \\
Phase-1-reset toehold & $\tau_{r1}$ & \texttt{TCAGTC} \\
Phase-1-reset branch-migration & $b_{r1}$ & \texttt{TCAGGCTCTCGTTCG} \\
\bottomrule
\end{tabular}
\end{table}

A concentration-encoded signal is a physical single strand formed by concatenating its toehold and identity domains. For example,
\begin{align}
P_0 &: 5'\text{-}t_0x_0\text{-}3' = \texttt{GTCAAGCAGCACAGAAGTTAC},\\
P_1 &: 5'\text{-}t_1x_1\text{-}3' = \texttt{GGTATGCTTCAGGCAATAGCA},\\
D &: 5'\text{-}t_d d\text{-}3' = \texttt{CGAAGTCCCATCAATCGTCAG},\\
F_{01} &: 5'\text{-}\tau_{01}b_{01}\text{-}3' = \texttt{CAGAGAGGTATGTTGGCTGTA}.
\end{align}
Here $P_0$ and $P_1$ encode two clock phases, $D$ is a drive signal, and $F_{01}$ is a finite reaction-fuel strand for the forward phase transition. A second primitive---phase reset---uses an independent fuel,
\begin{equation}
F_{r1}: 5'\text{-}\tau_{r1}b_{r1}\text{-}3' = \texttt{TCAGTCTCAGGCTCTCGTTCG},
\end{equation}
illustrating how separate reactions receive orthogonal toehold/branch-migration addresses.

The forward phase-transition primitive is not implemented by the fuel strand alone. One realized gate is a five-strand complex whose component strands, in compact domain notation, are
\begin{align}
\text{structural cap} &: \tau_{01}b_{01}x_0d,\\
\text{phase-0 protector} &: x_0,\\
\text{phase-1 payload} &: t_1x_1,\\
\text{spent payload} &: t_wx_w,\\
\text{gate backbone} &: d^*x_0^*b_{01}^*\tau_{01}^*x_0^*t_0^*x_1^*t_1^*x_w^*t_w^*.
\end{align}
The star denotes Watson--Crick complementarity. For example, the structural-cap strand is
\begin{equation}
5'\text{-}\texttt{CAGAGAGGTATGTTGGCTGTACAGCACAGAAGTTACCCCATCAATCGTCAG}\text{-}3'.
\end{equation}
The long complementary backbone sequesters the cap/protector/payload strands while leaving the intended interface exposed. Binding through an exposed toehold initiates branch migration, producing intermediate complexes and eventually releasing the next-phase payload while consuming finite reaction fuel and producing waste. Thus even a simple CRN-level transfer expands into multiple physical strands, duplex domains, intermediates, and fuels. This expansion is exactly why resource accounting at the DNA/DSD level can differ sharply from parameter count or FLOPs.

\subsection{Why physicalization changes the computing problem}
At the CRN level, Equation~\ref{eq:primer-mass-action} makes a molecular program look like an ODE\@. A DNA realization adds constraints that have no direct analogue in a digital neural network: every signal needs an addressable sequence/domain; gates and fuels occupy finite molecular inventory; intended and unintended hybridization compete; leak reactions can accumulate; and the same kinetic constants that control latency also affect numerical fidelity and stability. This is why we keep CRN semantics, DSD topology, DNA sequence assignment, kinetic calibration, and validation stage as separate layers instead of treating ``CRN executable'' and ``experimentally realized'' as synonyms.

\subsection{Relation to the molecularization pipeline}
The neural computations in the main paper are optimized before and during this lowering process. Molecular adaptation compensates for non-ideal primitive behavior; molecular architecture search changes which channels/structures should survive under compiler-level resource constraints; hard commitment creates a discrete molecular program; post-commit recovery repairs the resulting function shift; and autonomous fusion introduces chemical clock/control species so that sequencing can occur within the reaction network rather than through an external digital controller. Appendix~\ref{app:method} gives the exact optimization formulation used in the paper, while Appendix~\ref{app:autonomy} reports the DSD/DNA modeling assumptions and validation boundaries.

\section{Molecular Architecture Search and Physical Realization Concepts}
\label{app:conceptual-figures}
This section illustrates two design spaces that are easy to miss when molecularization is described only as a neural-network compression problem: (i) a single digital operator can admit several chemically distinct molecular realizations, and (ii) an abstract CRN must still be refined through strand-displacement mechanisms into explicit DNA strands. Quantitative evidence for the evaluated molecularization pipeline appears in Appendices~\ref{app:results} and~\ref{app:autonomy}.

\subsection{MAS as molecular implementation choice}
A matrix--vector product provides a simple example. For
\begin{equation}
 y_i=\sum_j w_{ij}x_j,
\end{equation}
the same algebraic contribution can be approximated by different molecular motifs: direct catalytic accumulation, buffered or sequestration-based transfer, threshold/seesaw constructions, dual-rail signed accumulation, or multi-step intermediates. These choices need not have the same transient error, leak sensitivity, response time, number of species/reactions, fuel demand, or ease of composition into a larger network. A broader molecular architecture search can therefore introduce a discrete implementation variable $m_\ell\in\mathcal M_\ell$ in addition to structural gates $z$ and adapted parameters $\phi$,
\begin{equation}
\min_{m,z,\phi}\;
\mathcal L_{\rm fid}(m,z,\phi)
+\lambda_s N_s(m,z)
+\lambda_r N_r(m,z)
+\lambda_f C_f(m,z)
+\lambda_{\rm rob}\,\mathbb E_{\xi}\!\left[\Delta_{\rm imp}(m,z,\phi;\xi)\right],
\label{eq:mas-motif-concept}
\end{equation}
where $N_s$ and $N_r$ are compiler-estimated species and reaction counts, $C_f$ denotes fuel or other resource demand, and $\Delta_{\rm imp}$ measures degradation under modeled imperfections $\xi$. Constraints can additionally encode latency, dynamic range, orthogonality, or physical realizability. The objective above is a conceptual extension of the same compiler-aware principle used in the reported experiments.

\begin{figure}[H]
\centering
\includegraphics[width=0.99\linewidth]{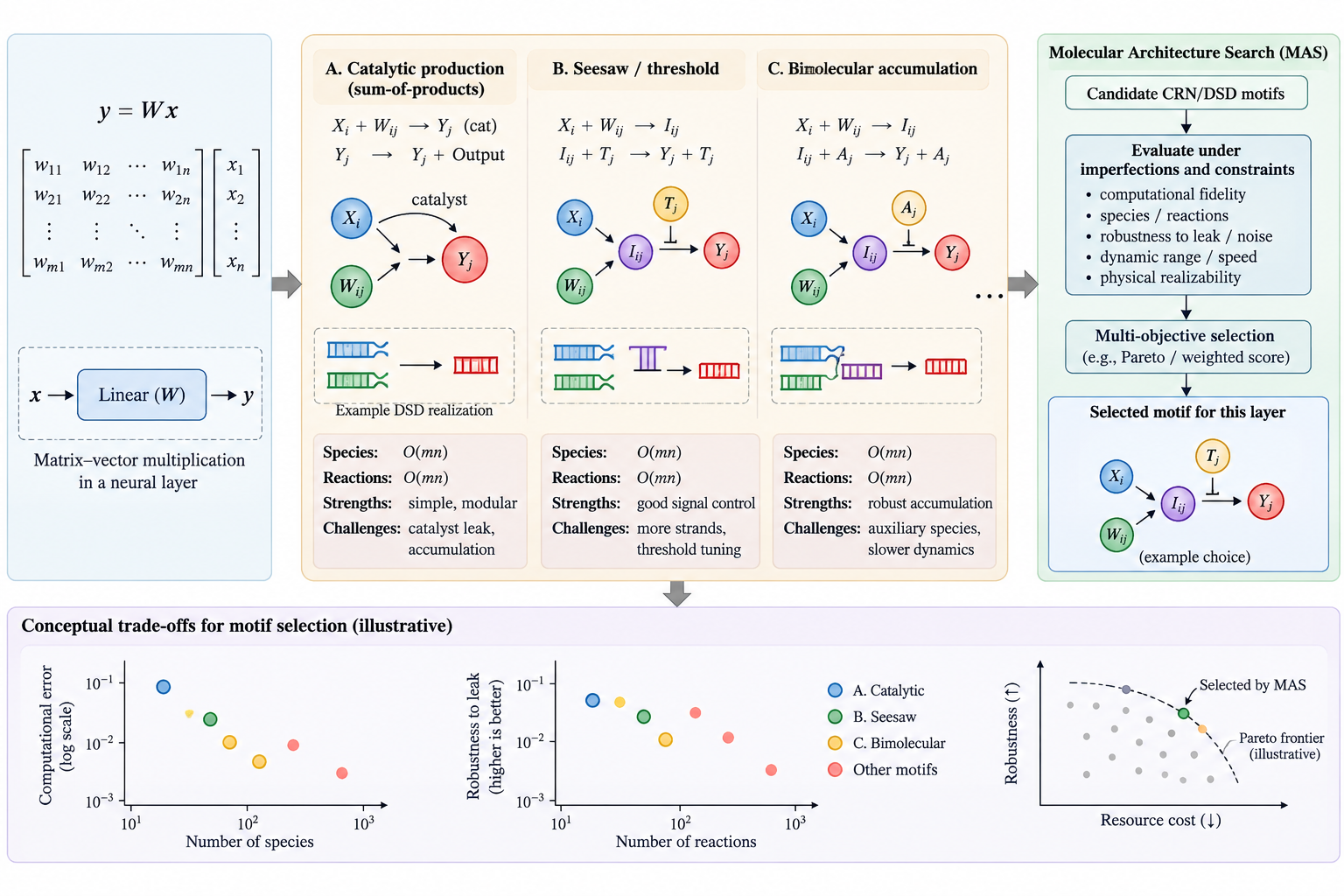}
\caption{Conceptual molecular architecture search for a matrix--vector operation. A single digital computation may admit multiple CRN/DSD realizations with different fidelity, robustness, kinetics, species/reaction counts, fuel demand, and composability; a compiler-aware search can select among Pareto-efficient implementations. The motif equations and trade-off points illustrate the broader design space, while the pretrained-model experiments search a restricted structural subspace.}
\label{fig:concept-mas}
\end{figure}

Figure~\ref{fig:concept-mas} visualizes this broader design space. The current pretrained-model experiments instantiate MAS over structural variables such as retained hidden channels and architecture-specific width/rank choices, with compiler-level molecular costs; the figure additionally shows the broader CRN/DSD motif space. This makes explicit why molecular architecture search can go beyond ordinary pruning: the search variable can include \emph{how} an operation is chemically realized, not only whether a digital channel is retained.

\paragraph{Search axes and scope.}
The molecular-architecture viewpoint naturally spans several levels, but the reported experiments intentionally validate them separately rather than claiming one joint end-to-end search. Table~\ref{tab:mas-search-axes} summarizes that distinction.

\begin{table}[H]
\centering
\setlength{\tabcolsep}{5pt}
\caption{Illustrative MAS search axes and their status in this paper. ``Reported'' means directly evaluated in the manuscript; the other rows identify broader molecularization design variables without claiming a joint search over them.}
\label{tab:mas-search-axes}
\begin{tabular}{p{0.18\linewidth}p{0.42\linewidth}p{0.28\linewidth}}
\toprule
Search level & Example variables & Status here \\
\midrule
Neural structure & hidden channels, width, rank, retained blocks & Reported / quantitatively evaluated \\
Candidate guard & compiler-aware MAS versus saliency under the same budget & Reported; independently selected \\
CRN motif & catalytic, buffered, threshold/seesaw, dual-rail, multi-step & Conceptual design space \\
Dynamics/control & rates, fuel, gain, clock topology, one-pot scheduling & Modeled and studied separately \\
DNA realization & gate family, domains, orthogonality, strand/complex design & Lowered and screened separately \\
\bottomrule
\end{tabular}
\end{table}

\clearpage
\subsection{From reaction motifs to physical DNA strands}
\begin{figure}[H]
\centering
\includegraphics[width=0.99\linewidth]{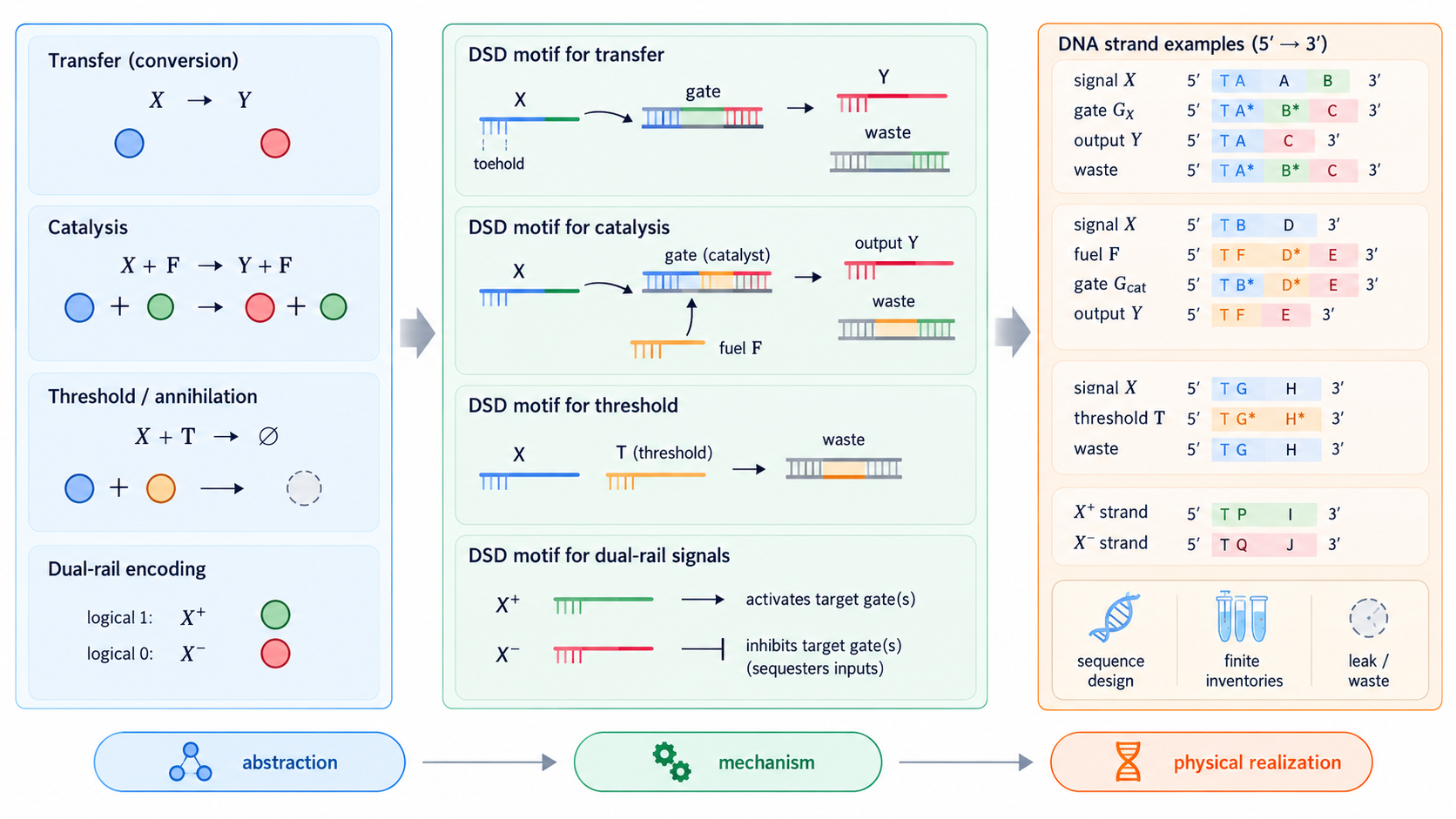}
\caption{Conceptual refinement from CRN-level computing primitives to strand-displacement mechanisms and DNA strand realizations. Exact sequence/domain examples are given in Appendix~\ref{app:dna-primer}.}
\label{fig:concept-dna}
\end{figure}

Figure~\ref{fig:concept-dna} provides the complementary physical-refinement view: CRN-level transfer, catalysis, thresholding, and signed/dual-rail abstractions are mapped to strand-displacement motifs and then to sequence-bearing DNA strands. Exact sequence/domain examples are given in Appendix~\ref{app:dna-primer}.

\section{External Software and Interoperability}
\label{app:external-software}
The reference implementation is designed to interoperate with established numerical, machine-learning, and DNA-programming software rather than reimplement every solver or verifier. Table~\ref{tab:external-software} summarizes the principal external libraries relevant to this work and distinguishes tools that directly support the reported language-model experiments from optional cross-checking or physical-modeling interfaces.

\begin{table}[H]
\centering
\caption{External software used by, or interfaced with, the reference implementation. ``Reported use'' states whether the present paper's quantitative results depend on that tool.}
\label{tab:external-software}
\begin{tabular}{@{}p{0.16\linewidth}p{0.45\linewidth}p{0.31\linewidth}@{}}
\toprule
Software & Role in the implementation & Reported use in this paper \\
\midrule
\href{https://pytorch.org/}{PyTorch}
& Primary tensor/autodiff runtime for molecularized neural modules, distillation, architecture optimization, and post-commit recovery.
& Used for the reported pretrained-model studies. \\
\addlinespace
\href{https://huggingface.co/docs/transformers/}{Hugging Face Transformers}
& Loads supported pretrained language-model architectures and exposes their modules for molecularization and evaluation.
& Used for the Qwen3 and SmolLM2 studies. \\
\addlinespace
\href{https://huggingface.co/docs/datasets/}{Hugging Face Datasets}
& Retrieves and caches public text datasets with explicit train/validation/test splits.
& Used to obtain WikiText-2 and the evaluation-only LAMBADA probe corpus. \\
\addlinespace
\href{https://docs.jax.dev/}{JAX}
& Optional differentiable execution frontend/backend for molecular CRN programs, including JIT compilation and automatic differentiation.
& Supported and conformance-tested; not required for the reported language-model results. \\
\addlinespace
\href{https://github.com/rtqichen/torchdiffeq}{torchdiffeq}
& Optional PyTorch ODE backend for well-mixed mass-action systems with direct or adjoint differentiation.
& Alternative numerical backend and semantic cross-check; not the source of the reported results. \\
\addlinespace
\href{https://github.com/SwissChardLeaf/icrn}{iCRN}
& Optional JAX backend for differentiable chemical reaction networks. The implementation maps the supported well-mixed mass-action subset into iCRN for independent backend execution.
& Used as an optional interoperability/conformance path, not as the source of the reported results. \\
\addlinespace
\href{https://github.com/DNA-and-Natural-Algorithms-Group/peppercornenumerator}{Peppercorn}
& Domain-level DNA strand-displacement reaction enumeration. The implementation can serialize realized DSD complexes to Peppercorn-compatible PIL/kernel structures.
& The reported oscillator structures can be exported through this interface, but no Peppercorn enumeration result is used in the reported oscillator metrics. \\
\addlinespace
\href{https://pypi.org/project/crnverifier/}{crnverifier}
& Checks formal/implementation CRN equivalence using CRN bisimulation or pathway-decomposition notions.
& Optional independent verification of exported CRN abstractions; not a source of model-quality results. \\
\addlinespace
\href{https://github.com/DNA-and-Natural-Algorithms-Group/nuskell}{Nuskell}
& Independent CRN-to-DSD reference compiler that can combine translation, enumeration, and CRN verification.
& Reference interoperability path; the primary DSD lowering does not depend on it. \\
\addlinespace
\href{https://github.com/DNA-and-Natural-Algorithms-Group/KinDA}{KinDA}
& Sequence/pathway-aware DSD kinetic analysis. The implementation can ingest externally produced effective-rate evidence with provenance.
& No KinDA-derived kinetics are used for the reported oscillator. \\
\addlinespace
\href{https://github.com/DNA-and-Natural-Algorithms-Group/multistrand}{Multistrand}
& Stochastic nucleic-acid kinetic simulation over secondary-structure energy landscapes; useful for displacement-time and leak characterization.
& No Multistrand-derived kinetics are used for the reported oscillator. \\
\bottomrule
\end{tabular}
\end{table}

The separation in the final column distinguishes implemented external-tool support from the evidence path exercised for each reported result. The autonomous-clock study in Appendix~\ref{app:autonomy} uses the sequence-resolved mass-action model with explicit finite resources and leak, while Peppercorn and KinDA/Multistrand provide independent downstream enumeration and kinetic-analysis paths for further physical closure without changing the logical compiler pipeline.

\section{Detailed Method and Mathematical Formulation}
\label{app:method}
\subsection{Digital teacher and molecularized student}
For an input token context $x$, let $f_\theta(x)$ be the frozen digital teacher and let $m_{\phi}(x)$ denote a module in which selected digital operators have been replaced by molecularly representable primitives. For a SwiGLU-style MLP,
\begin{equation}
 h(x)=W_d\left[\operatorname{SiLU}(W_gx)\odot(W_ux)\right],
\end{equation}
and the molecularized module replaces one or more primitive maps by $\widetilde{\operatorname{SiLU}}$, molecular linear maps, or resource-constrained factorizations. We retain the original surrounding model and replace only selected modules, making whole-model causal-LM NLL the final metric.

\subsection{Molecular adaptation}
Given calibration set $\mathcal D_c$, adaptation minimizes a mixture of local fidelity and task-level teacher matching,
\begin{align}
\mathcal L_{\mathrm{adapt}}(\phi)
&= \lambda_{\mathrm{loc}}\,\mathbb E_{x\sim\mathcal D_c}
\frac{\lVert m_\phi(x)-f_\theta^{(\mathrm{module})}(x)\rVert_2^2}
{\lVert f_\theta^{(\mathrm{module})}(x)\rVert_2^2+\epsilon} \\
&\quad + \lambda_{\mathrm{CE}}\,\mathcal L_{\mathrm{CE}}(\phi)
+ \lambda_{\mathrm{KL}}T^2 D_{\mathrm{KL}}\!\left(p_\theta^{(T)}\|p_\phi^{(T)}\right).
\end{align}
The implementation records the best calibration state starting with step zero, clips gradients, and rolls back if adaptation is destructive. This safeguard was crucial for the Qwen3 scale-transfer study.

\subsection{Resource-aware molecular architecture search}
For hidden channels $i=1,\dots,d$, define relaxed gates $z_i=\sigma(\alpha_i)$. Let $c_i^{(s)}$ and $c_i^{(r)}$ denote compiler-estimated marginal species and reaction costs; when used, $c_i^{(f)}$ denotes fuel or another resource cost. A generic molecular resource functional is
\begin{equation}
\mathcal R(z)=\sum_i z_i\left(w_s c_i^{(s)}+w_r c_i^{(r)}+w_f c_i^{(f)}\right).
\end{equation}
For the current Qwen3 SwiGLU channel model, channels have uniform marginal compiler cost; the resource-aware initialization therefore starts from a neutral expected keep fraction rather than inheriting a saliency ranking. MAS minimizes
\begin{equation}
\mathcal L_{\mathrm{MAS}}(\alpha)=\mathcal L_{\mathrm{fid}}(\phi,\sigma(\alpha))
+\lambda_R\Psi\big(\mathcal R(\sigma(\alpha)),B\big),
\end{equation}
with a hard post-search commit to the requested retained-channel count. $\Psi$ is implemented so the expected resource remains centered near budget $B$ during the relaxed search.

\subsection{Hard commitment and recovery}
Let $S_B$ be the index set of the highest-ranked channels satisfying the hard budget. Commitment defines $z_i^\star=\mathbf 1[i\in S_B]$. Since this projection is discrete and changes the local function discontinuously, we run a short post-commit recovery
\begin{equation}
\phi_B^\star=\arg\min_\phi \mathcal L_{\mathrm{adapt}}(\phi;z=z^\star),
\end{equation}
again with clipping and best-state rollback. SmolLM2 attribution shows that this stage becomes increasingly important as compression becomes stronger.

\subsection{Independent selector guard}
\label{app:selector}
Calibration $\mathcal D_c$, selection $\mathcal D_s$, and evaluation $\mathcal D_e$ are token-row disjoint. Candidate parameters and masks may depend on $\mathcal D_c$ but never on $\mathcal D_s$ or $\mathcal D_e$. After MAS and saliency candidates are fully built, the guard chooses
\begin{equation}
 k^\star=\arg\min_{k\in\{\mathrm{MAS},\mathrm{sal}\}}
 \operatorname{NLL}(f_k;\mathcal D_s).
\end{equation}
The final reported value is $\operatorname{NLL}(f_{k^\star};\mathcal D_e)$. We compute the post-hoc evaluation oracle only as a diagnostic; it never affects $k^\star$. Across the 27-point dense Qwen3 sweep, the selection decision matches this diagnostic oracle at all 27 points.

\subsection{CRN semantics and autonomous fusion}
A compiled CRN has species vector $x\in\mathbb R_+^n$, stoichiometric matrix $S$, and mass-action rate vector $v(x;k)$. Its continuous dynamics are
\begin{equation}
\frac{dx}{dt}=S\,v(x;k).
\end{equation}
An externally staged execution introduces boundaries between molecular stages. One-pot fusion instead augments the CRN with shared reservoirs and clock/control species $q$ so that stage-dependent reactions use rates $v_j(x,q;k)$ inside one autonomous dynamical system,
\begin{equation}
\frac{d}{dt}\begin{bmatrix}x\\q\end{bmatrix}
=\begin{bmatrix}S_x&0\\0&S_q\end{bmatrix}
\begin{bmatrix}v_x(x,q;k)\\v_q(x,q;k_q)\end{bmatrix}.
\end{equation}
The clock is therefore part of the molecular program rather than an external digital scheduler.

\subsection{DSD and DNA realization}
CRN reactions are lowered into DSD motifs and logical domains, then assigned physical domains/sequences. The paper's physical evidence tracks (i) value closure, (ii) strand/complex realization, (iii) sequence-risk screens, (iv) exact kernel serialization, (v) finite-resource dynamics, and (vi) robustness. For the structures discussed here, the sequence/kernel representation explicitly specifies the species, domains, complexes, and reactions needed for downstream domain-level enumeration; Appendix~\ref{app:limitations} summarizes the physical-validation boundary.

\section{Theoretical Perspectives and Idealized Justifications}
\label{app:theory}

The empirical study is the primary evidence in this paper. This section records several simple idealized results that clarify why the pipeline is structured as molecularize--adapt--select--commit--recover and why autonomous fusion is evaluated using phase purity and leak. The statements are not intended as a full theory of molecular neural networks; their assumptions are made explicit so that the connection to the practical system is clear.

\subsection{A finite-candidate reliability bound for the selector guard}
\label{app:theory-selector}
Suppose $K$ fully constructed candidates are functions only of the calibration data and are therefore fixed before a held-out selection set $\mathcal D_s=\{X_i\}_{i=1}^{n}$ is examined. Let $\ell_k(X)\in[0,M]$ be a bounded per-row selection loss for candidate $k$, with population loss $L_k=\mathbb E[\ell_k(X)]$ and empirical loss $\widehat L_k=n^{-1}\sum_i\ell_k(X_i)$. Let
\begin{equation}
\widehat k=\arg\min_k \widehat L_k,
\qquad
k^\star=\arg\min_k L_k.
\end{equation}
By Hoeffding's inequality and a union bound, with probability at least $1-\delta$,
\begin{equation}
\max_{1\le k\le K}|\widehat L_k-L_k|
\le
M\sqrt{\frac{\log(2K/\delta)}{2n}}
\equiv \epsilon_n.
\end{equation}
On this event,
\begin{align}
L_{\widehat k}
&\le \widehat L_{\widehat k}+\epsilon_n
\le \widehat L_{k^\star}+\epsilon_n
\le L_{k^\star}+2\epsilon_n,
\end{align}
so the population regret of the empirical selector is bounded by
\begin{equation}
L_{\widehat k}-\min_k L_k
\le 2M\sqrt{\frac{\log(2K/\delta)}{2n}}.
\label{eq:selector-bound}
\end{equation}
The important structural point is the $\log K$ dependence: selecting among a small, preconstructed candidate set is statistically much easier than searching a large architecture space on the same held-out data. In our study $K=2$ (MAS and saliency) after candidate construction is complete. Causal-LM NLL is formally unbounded, so Equation~\ref{eq:selector-bound} should be read as an idealization for bounded/clipped row losses; an analogous statement follows under a sub-Gaussian tail assumption. Selection samples drawn from natural text are also not perfectly independent, reducing the effective sample size. The bound therefore motivates, but does not guarantee, low selector regret. The observed 27/27 agreement with the post-hoc evaluation oracle is empirical evidence beyond this idealized argument.

\subsection{How local molecularization error can propagate to task loss}
Consider a composition
\begin{equation}
f=F_L\circ F_{L-1}\circ\cdots\circ F_1
\end{equation}
and a molecularized approximation $\widetilde f=\widetilde F_L\circ\cdots\circ\widetilde F_1$. Assume $F_\ell$ is $K_\ell$-Lipschitz on the relevant activation region and that
\begin{equation}
\|\widetilde F_\ell(u)-F_\ell(u)\|\le \varepsilon_\ell
\end{equation}
for states visited by the two executions. If $d_\ell$ is the activation discrepancy after layer $\ell$, then
\begin{equation}
d_\ell\le \varepsilon_\ell+K_\ell d_{\ell-1},
\end{equation}
and induction yields the telescoping bound
\begin{equation}
\|\widetilde f(x)-f(x)\|
\le
\sum_{\ell=1}^{L}\varepsilon_\ell
\prod_{j=\ell+1}^{L}K_j.
\label{eq:molecularization-error-bound}
\end{equation}
Equation~\ref{eq:molecularization-error-bound} explains why small local molecular primitive errors can still matter at whole-model scale and why adaptation before structural compression is useful: adaptation seeks to reduce the $\varepsilon_\ell$ terms induced by changing the substrate. Hard commitment can abruptly increase one or more $\varepsilon_\ell$, motivating a second recovery stage after the discrete projection.

For a token with logit vector $z$ and target $y$, cross-entropy is
\begin{equation}
\ell(z,y)=\log\sum_j e^{z_j}-z_y.
\end{equation}
Its gradient has $\ell_1$ norm at most $2$, so by the mean-value theorem
\begin{equation}
|\ell(\widetilde z,y)-\ell(z,y)|
\le 2\|\widetilde z-z\|_\infty.
\label{eq:nll-logit-bound}
\end{equation}
Thus any bound on propagated logit error induces a corresponding (generally loose) bound on per-token NLL shift. This provides a formal connection between local fidelity losses used during molecular adaptation and the whole-model NLL ultimately reported in the experiments.

\subsection{Why retained-width budgets produce approximately affine molecular cost}
The resource objective in Equation~\ref{eq:main-resource} is additive at the candidate level. A simple abstraction makes the budget behavior explicit. Let a module have $h$ optional hidden channels, fixed compiler overhead $C_0$, and marginal molecular cost $c_i$ per retained channel. For binary gates $z_i$,
\begin{equation}
C(z)=C_0+\sum_{i=1}^{h}z_i c_i.
\label{eq:additive-cost}
\end{equation}
If marginal costs are uniform, $c_i=c$, and exactly $m=\rho h$ channels are retained, then
\begin{equation}
C(\rho)=C_0+\rho h c.
\label{eq:affine-cost}
\end{equation}
The variable part of cost therefore scales linearly with retained width, while fixed gate, interface, and control overhead does not disappear. This is the reason a 50\% hidden-width commitment can approximately halve reaction payload while reducing species count by a smaller fraction. More detailed compilers can break additivity through carrier sharing, domain reuse, spatial organization, or autonomous control chemistry; such departures are precisely why molecular compiler estimates are more informative than parameter count alone.

\subsection{Idealized equivalence of staged and one-pot execution}
Let $f_j(x)$ be the vector field of stage $j\in\{1,\dots,J\}$. An externally scheduled implementation can be represented as a switched system
\begin{equation}
\dot x(t)=\sum_{j=1}^{J}q_j(t)f_j(x(t)),
\label{eq:scheduled-system}
\end{equation}
where $q_j(t)\in\{0,1\}$ and exactly one stage is active at each time. An autonomous one-pot realization replaces the ideal schedule by molecular gate activities $\widehat q_j(t)\ge0$ and includes residual leak/control error $g(t,x)$,
\begin{equation}
\dot{\widehat x}(t)
=\sum_{j=1}^{J}\widehat q_j(t)f_j(\widehat x(t))+g(t,\widehat x(t)).
\label{eq:onepot-system}
\end{equation}
Assume $\sum_j\widehat q_j(t)=1$, every $f_j$ is $L$-Lipschitz, $\|f_j(x)\|\le F$ on the relevant region, and $\|g(t,x)\|\le\eta$. Gronwall's inequality gives the coarse trajectory bound
\begin{equation}
\|\widehat x(T)-x(T)\|
\le e^{LT}
\left[
F\int_0^T\sum_{j=1}^{J}|\widehat q_j(t)-q_j(t)|\,dt
+\eta T
\right].
\label{eq:onepot-bound}
\end{equation}
If molecular gating exactly reproduces the external schedule and leak vanishes, Equation~\ref{eq:onepot-bound} collapses to zero and the one-pot trajectory is equivalent to the ideal switched execution. In practice, phase overlap, incomplete phase progression, and leak contribute to the two error terms. This is why the autonomy study measures sustained cycles, final phase mass, leak sinks, and perturbation robustness rather than treating boundary removal alone as sufficient evidence of functional equivalence.

\subsection{Volume--noise--fuel scaling}
Equation~\ref{eq:motivation-molecule-count} implies that, at fixed concentration, the number of molecules representing a signal scales as $O(V)$. In an ideal Poisson regime the relative copy-number noise scales as $O(V^{-1/2})$ via Equation~\ref{eq:motivation-shot-noise}. If a fixed fraction of a fuel population is consumed during execution, chemical material use and the free-energy bookkeeping in Equation~\ref{eq:motivation-chemical-work} also scale approximately as $O(V)$. These relations expose a basic physical tradeoff:
\begin{equation}
\text{smaller volume}
\quad\Rightarrow\quad
\text{less material/fuel but larger relative fluctuations}.
\end{equation}
This does not determine an optimal volume---transport, surface effects, reaction times, and readout matter as well---but it illustrates why a molecular-resource objective eventually needs stochastic and physical terms in addition to species/reaction counts.

\subsection{Scope of the theory}
The bounds above are deliberately conservative and substrate-agnostic. They do not model sequence-specific hybridization, diffusion-limited transport, spatial compartments, stochastic reaction networks at low copy number, or non-equilibrium fuel regeneration. Their purpose is narrower: to make explicit the assumptions under which (i) a small held-out selector is statistically sensible, (ii) local molecular fidelity can influence whole-model task loss, (iii) retained width maps to molecular cost, and (iv) autonomous phase control can approximate externally staged execution. The empirical sections test these ideas in the concrete compiler/model setting used in this paper.

\section{Complete Experimental Results}
\label{app:results}
This appendix collects the quantitative results that support the main-paper claims. Resource quantities have different semantics across model families and are therefore reported in separate tables rather than merged onto a single axis. Qwen3 budgets are retained hidden-channel fractions of eight selected MLPs; the SmolLM2 study reports compiler-estimated species/reaction counts for the selected Transformer MLP family; and the Mamba study reports its architecture-specific molecular-resource, latency, and fuel fractions.

\subsection{Mechanism study: molecularization, adaptation, structural commitment, and recovery}
The five-stage block-scale mechanism study is promoted to Table~\ref{tab:block-mechanism-main} in the main paper because it gives the most direct view of the complete molecularize--adapt--search--commit--recover sequence. The corresponding mean-squared errors are $2.505\times10^{-6}$ after direct molecularization, $8.132\times10^{-7}$ after molecular retraining, $1.584\times10^{-6}$ after soft MAS search, $5.377\times10^{-6}$ immediately after hard 50\% commitment, and $1.033\times10^{-6}$ after post-commit recovery. Thus the same qualitative conclusion holds in both relative-$\ell_2$ and MSE: substrate adaptation repairs molecularization error, commitment buys resources at a fidelity cost, and recovery repairs much of the commitment shift without restoring resources.

\subsection{Pretrained SmolLM2: molecularization and matched-treatment attribution}
The pretrained SmolLM2 experiment supplies the main causal ablation. The digital teacher has held-out NLL 3.24923. Direct molecularization raises NLL to 4.60435, a penalty of 1.35512. Molecular retraining alone reaches 3.63542, recovering 0.96893 NLL, or 71.5\% of the molecularization penalty, without changing the full-budget compiler resource count.

\begin{table}[H]
\centering
\caption{Full-budget SmolLM2 molecularization and adaptation. Species/reaction counts refer to the molecularized selected MLP family.}
\label{tab:smollm2-adaptation}
\begin{tabular}{lrrrr}
\toprule
Stage & Held-out NLL & $\Delta$NLL vs.\ digital & Species & Reactions \\
\midrule
Digital teacher & 3.24923 & 0 & -- & -- \\
Molecularized & 4.60435 & +1.35512 & 529,920 & 159,805,440 \\
Molecular retraining & 3.63542 & +0.38619 & 529,920 & 159,805,440 \\
\bottomrule
\end{tabular}
\end{table}

The main paper promotes the full 100/75/50/25\% fidelity/resource trajectory to Table~\ref{tab:smollm2-resource-main} and the complete matched-treatment selector comparison to Table~\ref{tab:smollm2-matched-main}.

The promoted matched-treatment table compares pruning-only baselines, matched retraining/recovery baselines, and MAS with and without post-commit recovery under the same 75/50/25\% budgets.

The gap between the last two rows isolates post-commit recovery: 0.146, 0.301, and 0.986 NLL at 75/50/25\% budgets. Thus recovery becomes more valuable as the structural commitment becomes more aggressive. At the 50\% reaction budget, the final NLL 4.2927 is also lower than the uncompressed naively molecularized NLL 4.6043, showing that adaptation plus structure optimization can outperform direct molecularization while using half of the modeled reactions.

\subsection{Qwen3: adaptation benefit before structural search}
The budget-independent digital, naively molecularized, and retrained NLL values for Qwen3-0.6B/1.7B/4B are promoted to Table~\ref{tab:main-adaptation} in the main paper because they establish the substrate-adaptation effect before structural search. The dense tables below then report the subsequent candidate-selection and compression behavior across all nine retained-channel budgets.

\subsection{Scope of the Qwen3 intervention}
A Qwen3 budget is local to eight selected decoder MLPs. It should therefore not be read as a whole-model compression ratio. Qwen3-0.6B and 1.7B contain 28 decoder layers, while Qwen3-4B contains 36~\citep{yang2025qwen3}; the intervention touches 28.6\%, 28.6\%, and 22.2\% of decoder MLPs, respectively. For the bias-free SwiGLU hidden path used here, gate/up/down projection weights scale linearly with intermediate width. Thus retaining fraction $b$ in the eight selected MLPs removes a fraction $(1-b)\,8/L$ of all decoder-MLP hidden-path weights, where $L$ is the decoder-layer count. Table~\ref{tab:qwen-scope} quantifies this distinction. The fraction of \emph{whole-model} parameters changed is smaller still because attention, embeddings, normalization, and all unselected MLPs are untouched.

\begin{table}[H]
\centering
\caption{Qwen3 intervention scope. ``All-MLP removed'' is the fraction of decoder-MLP hidden-path weights removed across the full decoder stack, not a whole-model compression percentage.}
\label{tab:qwen-scope}
\begin{tabular}{lrrrr}
\toprule
Model & Selected/total MLPs & 75\% budget & 50\% budget & 10\% budget \\
\midrule
Qwen3-0.6B & 8/28 & 7.1\% & 14.3\% & 25.7\% \\
Qwen3-1.7B & 8/28 & 7.1\% & 14.3\% & 25.7\% \\
Qwen3-4B   & 8/36 & 5.6\% & 11.1\% & 20.0\% \\
\bottomrule
\end{tabular}
\end{table}

\subsection{Dense Qwen3 selected-MLP budget sweep}
All Qwen3 points use eight selected MLPs, 16 calibration sequences, 16 selection sequences, and 256 untouched evaluation sequences of length 128 from WikiText-2. Figure~\ref{fig:qwen_dense} in the main paper shows the MAS-versus-saliency crossover; positive advantage means lower evaluation NLL for MAS. The compact per-scale selector summary is promoted to Table~\ref{tab:selector-main}; the dense tables below retain every operating point. The independent selector agrees with the post-hoc evaluation oracle at all 27 points, and no rollback was triggered across the 40 adaptation records. These 27 cells share the frozen dataset partitions and protocol, so they are operating-point breadth rather than independent repeated trials.

\begin{table}[H]
\centering
\caption{Complete dense sweep for Qwen3-0.6B. $\Delta$NLL is relative to the digital model. ``Recovered'' is the fraction of the naive molecularization penalty removed by the final guarded model; negative values mean the final compressed model is worse than naive molecularization. MAS advantage is saliency NLL minus MAS NLL. Jaccard compares the MAS and saliency selected-channel sets.}
\label{tab:qwen06-dense}
\begin{tabular}{rrrrrrr}
\toprule
Budget & Guarded NLL & $\Delta$NLL & Recovered & MAS adv. & Choice & Jaccard \\
\midrule
90\% & 3.5495 & +0.3131 & 88.9\% & +0.1598 & MAS & 0.806 \\
80\% & 3.5773 & +0.3408 & 87.9\% & +0.3475 & MAS & 0.625 \\
70\% & 3.6606 & +0.4242 & 84.9\% & +0.5487 & MAS & 0.482 \\
60\% & 3.7058 & +0.4693 & 83.3\% & +0.8916 & MAS & 0.365 \\
50\% & 3.8817 & +0.6452 & 77.1\% & +1.2037 & MAS & 0.274 \\
40\% & 4.3927 & +1.1563 & 59.0\% & +1.1998 & MAS & 0.203 \\
30\% & 4.8277 & +1.5913 & 43.5\% & +1.4433 & MAS & 0.148 \\
20\% & 5.1440 & +1.9075 & 32.3\% & +1.8574 & MAS & 0.106 \\
10\% & 6.4509 & +3.2145 & -14.1\% & +1.7739 & MAS & 0.061 \\
\bottomrule
\end{tabular}
\end{table}

\begin{table}[H]
\centering
\caption{Complete dense sweep for Qwen3-1.7B. Column definitions match Table~\ref{tab:qwen06-dense}.}
\label{tab:qwen17-dense}
\begin{tabular}{rrrrrrr}
\toprule
Budget & Guarded NLL & $\Delta$NLL & Recovered & MAS adv. & Choice & Jaccard \\
\midrule
90\% & 3.1982 & +0.3191 & 79.3\% & +0.1269 & MAS & 0.808 \\
80\% & 3.2114 & +0.3323 & 78.4\% & +0.2733 & MAS & 0.640 \\
70\% & 3.3260 & +0.4469 & 71.0\% & +0.3210 & MAS & 0.499 \\
60\% & 3.3777 & +0.4986 & 67.7\% & +0.4956 & MAS & 0.382 \\
50\% & 3.4618 & +0.5827 & 62.2\% & +0.5979 & MAS & 0.289 \\
40\% & 3.5694 & +0.6903 & 55.2\% & +0.6532 & MAS & 0.222 \\
30\% & 4.1821 & +1.3030 & 15.5\% & +0.2682 & MAS & 0.159 \\
20\% & 4.9399 & +2.0608 & -33.7\% & -0.7694 & Saliency & 0.107 \\
10\% & 6.1619 & +3.2828 & -112.9\% & -2.8991 & Saliency & 0.065 \\
\bottomrule
\end{tabular}
\end{table}

\begin{table}[H]
\centering
\caption{Complete dense sweep for Qwen3-4B. Column definitions match Table~\ref{tab:qwen06-dense}.}
\label{tab:qwen4-dense}
\begin{tabular}{rrrrrrr}
\toprule
Budget & Guarded NLL & $\Delta$NLL & Recovered & MAS adv. & Choice & Jaccard \\
\midrule
90\% & 2.8624 & +0.1778 & 89.8\% & +0.0671 & MAS & 0.811 \\
80\% & 2.9210 & +0.2364 & 86.5\% & +0.0945 & MAS & 0.641 \\
70\% & 2.9633 & +0.2788 & 84.1\% & +0.1729 & MAS & 0.511 \\
60\% & 3.0123 & +0.3277 & 81.3\% & +0.3156 & MAS & 0.404 \\
50\% & 3.0595 & +0.3749 & 78.6\% & +0.5832 & MAS & 0.318 \\
40\% & 3.2170 & +0.5324 & 69.6\% & +0.8145 & MAS & 0.258 \\
30\% & 3.4061 & +0.7215 & 58.8\% & +0.9357 & MAS & 0.210 \\
20\% & 3.6182 & +0.9336 & 46.7\% & +1.1175 & MAS & 0.169 \\
10\% & 4.5867 & +1.9021 & -8.6\% & +0.8695 & MAS & 0.132 \\
\bottomrule
\end{tabular}
\end{table}

Two additional diagnostics are worth noting. First, the MAS/saliency Jaccard overlap decreases markedly as the budget tightens, indicating that the resource-aware search is not merely reproducing the saliency ranking. Across the dense sweep the overlap ranges from 0.061--0.806 (0.6B), 0.065--0.808 (1.7B), and 0.132--0.811 (4B). Second, the selector's two switches to saliency occur exactly where MAS becomes worse on the untouched evaluation set, giving zero post-hoc regret without using the evaluation set for selection.

\subsection{Evaluation-only cross-corpus transfer probe}
\label{app:qwen-cross-corpus}
To test whether candidate selection is narrowly tied to the primary WikiText corpus, we freeze the already-trained molecularized candidates and the WikiText validation-guard decision, then evaluate them on English LAMBADA~\citep{paperno2016lambada}. The probe uses 256 non-overlapping 128-token windows (32,768 tokens) formed by deterministic EOS-delimited packing. LAMBADA is never used for adaptation, MAS, saliency construction, or candidate selection, so the post-hoc LAMBADA oracle below is diagnostic only.

\begin{table}[!htbp]
\centering
\caption{Evaluation-only LAMBADA transfer probe. ``Base'' is the unmodified digital-model NLL on the probe. The guarded candidate is fixed by WikiText validation before any LAMBADA evaluation. Regret is guarded NLL minus the better of the MAS and saliency probe NLLs.}
\label{tab:qwen-cross-corpus}
\begin{tabular}{lrrrrrr}
\toprule
Model & Budget & Base & MAS & Saliency & Guarded & Regret \\
\midrule
Qwen3-0.6B & 75\% & 3.7321 & 4.1320 & 5.1156 & 4.1320 & 0.0000 \\
Qwen3-0.6B & 50\% & 3.7321 & 4.4407 & 6.5955 & 4.4407 & 0.0000 \\
Qwen3-1.7B & 75\% & 3.5487 & 4.0169 & 4.3915 & 4.0169 & 0.0000 \\
Qwen3-1.7B & 50\% & 3.5487 & 4.1462 & 4.8115 & 4.1462 & 0.0000 \\
Qwen3-4B & 75\% & 3.4492 & 3.7171 & 4.0751 & 3.7171 & 0.0000 \\
Qwen3-4B & 50\% & 3.4492 & 3.8291 & 4.8625 & 3.8291 & 0.0000 \\
\bottomrule
\end{tabular}
\end{table}

The WikiText selector therefore matches the secondary-corpus post-hoc candidate oracle in 6/6 operating points, with zero observed mean and maximum transfer regret. MAS is the LAMBADA oracle in every cell and improves over saliency by 0.358--2.155 NLL. The larger MAS advantage at 50\% than 75\% for all three scales mirrors the primary held-out trend. These six cells share one frozen protocol and one secondary corpus; they support cross-corpus candidate-choice transfer but are not independent replications or evidence of broad task generalization.

\subsection{Mamba architecture transfer and multi-axis resources}
The Mamba digital teacher NLL is 3.40430, and a shape-preserving reload matches it within roughly $2.5\times10^{-5}$ NLL. The main paper quotes representative 50\% resource fractions, while Table~\ref{tab:mamba-full} below retains the complete naive and adapted multi-axis comparison. The molecular-resource, latency, and fuel fractions are family-specific compiler/model estimates and should not be interpreted as Qwen3 selected-MLP budgets.

\begin{table}[H]
\centering
\caption{Complete Mamba structural-compression study. ``Adapted'' means pre-commit distillation plus post-commit recovery with the declared structure re-applied. Param., molecular, latency, and fuel columns are fractions of the uncompressed reference.}
\label{tab:mamba-full}
\setlength{\tabcolsep}{3.5pt}
\begin{tabular}{llrrrrrr}
\toprule
Structure & Budget & NLL & Param. & Molecular & Latency & Fuel & $\Delta$NLL \\
\midrule
Width, naive & 75\% & 10.5896 & 0.8248 & 0.7875 & 0.8875 & 0.7786 & +7.1853 \\
Width, adapted & 75\% & 4.5999 & 0.8248 & 0.7875 & 0.8875 & 0.7786 & +1.1956 \\
Width, naive & 50\% & 13.9189 & 0.6496 & 0.5250 & 0.7750 & 0.5132 & +10.5146 \\
Width, adapted & 50\% & 7.0477 & 0.6496 & 0.5250 & 0.7750 & 0.5132 & +3.6434 \\
Width, naive & 25\% & 40.9040 & 0.4744 & 0.2625 & 0.6625 & 0.2536 & +37.4997 \\
Width, adapted & 25\% & 10.1029 & 0.4744 & 0.2625 & 0.6625 & 0.2536 & +6.6986 \\
\midrule
Width+rank, naive & 75\% & 11.0459 & 0.8192 & 0.5858 & 0.8098 & 0.5746 & +7.6416 \\
Width+rank, adapted & 75\% & 6.1340 & 0.8192 & 0.5858 & 0.8098 & 0.5746 & +2.7297 \\
Width+rank, naive & 50\% & 24.5455 & 0.5865 & 0.3410 & 0.6394 & 0.3287 & +21.1412 \\
Width+rank, adapted & 50\% & 9.1851 & 0.5865 & 0.3410 & 0.6394 & 0.3287 & +5.7808 \\
Width+rank, naive & 25\% & 78.0698 & 0.3994 & 0.1458 & 0.4886 & 0.1383 & +74.6655 \\
Width+rank, adapted & 25\% & 31.8185 & 0.3994 & 0.1458 & 0.4886 & 0.1383 & +28.4142 \\
\bottomrule
\end{tabular}
\end{table}

The width-only comparison is the cleanest architecture-transfer result: adaptation changes NLL from 10.59 to 4.60 at 75\%, 13.92 to 7.05 at 50\%, and 40.90 to 10.10 at 25\%, without changing the committed structural resource fractions. Width+rank reaches lower modeled resource fractions but incurs a larger task-fidelity cost, exposing the expected Pareto trade-off rather than a universally dominant structural family.

\subsection{Statistical interpretation}
Random structural baselines are stochastic and are reported with multi-seed statistics in the SmolLM2 study. MAS, saliency, magnitude, and deterministic adaptation repetitions are bitwise identical under the recorded configuration, so they are reported as deterministic operating points rather than as artificial independent-seed distributions. For Qwen3, evidential breadth comes from model scale, budget, structural disagreement between candidates, and the 32,768 untouched held-out tokens per operating point.

\section{Autonomous Molecular Execution and Physicalization Evidence}
\label{app:autonomy}
This appendix collects the compiler and sequence-resolved evidence behind the autonomous-execution contribution. The resource counts below are compiler/model quantities used to track where resources are removed, shared, or added; Appendix~\ref{app:limitations} consolidates the physical-evidence boundary.

\subsection{Structural reduction versus one-pot autonomy}
The block-scale SwiGLU study separates two effects that are easy to conflate. First, structural commitment reduces the computation itself: eight hidden channels become four, species decrease from 96 to 56 (41.7\%), and reactions decrease from 288 to 144 (50\%). Second, one-pot lowering internalizes the scheduler using molecular phase/control chemistry. The final autonomous program has 64 species and 488 reactions, uses one shared finite drive reservoir, and removes four externally scheduled boundaries. Thus the final autonomous program still uses fewer species than the original uncompressed molecular structure (64 versus 96), but it has more raw reactions because clocking and phase gating are now explicit molecular chemistry. We therefore treat \emph{resource compression} and \emph{autonomy/boundary removal} as distinct compiler objectives.

The resource trajectory for this SwiGLU mechanism is promoted to Table~\ref{tab:swiglu-main} in the main paper.

The generic graph-fusion conformance test provides a separate compiler check: a three-stage DAG is fused into one autonomous program, two internal carriers are coalesced, and the resulting clock-gated program contains nine species and nine reactions. A deliberately tight eight-species budget rejects the full three-stage group, demonstrating that fusion decisions are constrained by explicit resource budgets rather than performed unconditionally. The fused program is numerically executable on an independent mass-action ODE backend.

\subsection{Mamba value closure and boundary removal}
The Mamba reference begins from seven logical composite stages and lowers them into one fully value-closed molecular program, eliminating six externally scheduled stage boundaries. The pre-fusion composite accounting contains 98 species and 101 reactions; the fully inlined autonomous program contains 229 species and 294 reactions across 21 carrier families. These counts are not a resource-reduction claim: the fused representation makes previously separate value operators, causal patch routing, selective-scan arithmetic, and control chemistry explicit in a single executable molecular namespace. Its evidence is therefore complementary to the SwiGLU compression result: Mamba primarily demonstrates value closure and autonomous scheduling, whereas the SwiGLU structural study cleanly isolates payload resource reduction.

The main paper summarizes the cross-system boundary-removal counts; the paragraphs here retain the complete interpretation of why the counts differ across systems.

\subsection{Sequence-resolved DSD/DNA realization}
The physical-closure study realizes the autonomous control chemistry through explicit DNA domains, strands, complexes, and sequence-aware effective kinetics; the main paper quotes a compact subset of these counts. The canonical realization contains 36 physical domains, 198 strands, 36 realized complexes, and nine DSD motif families. The subsequent exact kernel serialization contains 54 kernel complexes plus 18 free complexes and 279 paired-domain occurrences. The sequence screening reports zero sequence-crosstalk warnings in this realization, while explicit modeled leak pathways remain and are propagated into the dynamical studies.

\begin{table}[H]
\centering
\caption{Sequence-resolved DSD/DNA realization statistics and the external-enumerator/kinetic-calibration status recorded for the reported oscillator study.}
\label{tab:dna-realization}
\begin{tabular}{lr}
\toprule
Quantity & Value \\
\midrule
Physical domains & 36 \\
DNA strands & 198 \\
Realized complexes & 36 \\
DSD motif families & 9 \\
Explicit modeled leak pathways & 29 \\
Kernel complexes & 54 \\
Free complexes & 18 \\
Paired-domain occurrences & 279 \\
Externally calibrated displacement interfaces & 0 / 27 \\
External domain-level enumerator executed & No \\
\bottomrule
\end{tabular}
\end{table}

\subsection{Clock physicalization progression}
Table~\ref{tab:clock-main} in the main paper promotes the complete three-design clock progression together with terminal leak. The key distinction is qualitative: finite DSD control and generic regeneration fail to complete a cycle, whereas the oscillator-specific catalytic topology reaches multiple sustained cycles while retaining substantial phase mass and fuel. The detailed robustness and redesign analyses remain below.

\subsection{Bounded robustness and evidence-conditioned redesign}
The catalytic topology is evaluated under 24 deterministic bounded perturbations of effective catalytic rates, fuel, and leak; the main paper quotes the pass count while the complete quantiles are retained here. Twenty-three of 24 perturbations pass the joint multicycle/mass/fuel/leak gate. The 5th/50th/95th percentiles of phase-progress cycle count are 4.97/5.91/6.65, and the corresponding modeled-period percentiles are 308/356/426~s. The 5th percentile of final phase mass is 0.933 and that of fuel retention is 0.480; the 95th percentile of the leak sink is 0.090.

\begin{table}[H]
\centering
\caption{Robustness summary for the catalytic sequence-resolved model. Quantiles describe the deterministic bounded perturbation set; they are not experimental confidence intervals.}
\label{tab:clock-robustness}
\begin{tabular}{lrrr}
\toprule
Metric & 5th pct. & Median & 95th pct. \\
\midrule
Phase-progress cycles & 4.973 & 5.909 & 6.646 \\
Modeled period (s) & 307.96 & 356.01 & 426.10 \\
Final phase mass & 0.933 & -- & -- \\
Fuel retention & 0.480 & -- & -- \\
Leak sink & -- & -- & 0.0900 \\
\bottomrule
\end{tabular}
\end{table}

A bounded evidence-conditioned redesign then improves the conservative multicycle/leak trade-off. Table~\ref{tab:clock-redesign} shows the before/after comparison. The 5th percentile of cycle count rises from 4.92 to 5.27 and the 95th percentile of the leak sink falls from 0.0783 to 0.0465, while the bounded perturbation success fraction remains 1.0 in the redesign study. The 5th percentile of fuel retention is essentially unchanged (0.535 versus 0.533), indicating that the improvement is primarily a topology/rate trade-off rather than a larger fuel reserve.

\begin{table}[H]
\centering
\caption{Evidence-conditioned catalytic redesign. The scalar score is the fixed internal multi-objective design score used only to select among the bounded redesign candidates.}
\label{tab:clock-redesign}
\begin{tabular}{lrrrr}
\toprule
Design & Score & Cycles 5th pct. & Fuel 5th pct. & Leak 95th pct. \\
\midrule
Baseline catalytic design & 7.2689 & 4.9215 & 0.5348 & 0.07835 \\
Selected redesign & 7.5701 & 5.2717 & 0.5326 & 0.04654 \\
\bottomrule
\end{tabular}
\end{table}

\subsection{External measured-data interoperability anchor}
Separately from the oscillator study, the external-evidence interface ingests four published DNA--DNA relative-rate measurements from \citet{ratajczyk2025dnarna}. Three rows are used by the interoperability demonstration and one is held out for a pipeline-integrity check. This experiment verifies that measured literature data can be represented with provenance and passed through the evidence interface; the oscillator study and the external-data interoperability path remain distinct evidence tracks.

\subsection{Evidence provenance}
The autonomous-control results above use sequence-resolved mass-action models with explicit DNA domains, strands, complexes, finite gate/fuel inventories, waste, and leak. Sequence-aware effective interface kinetics drive the oscillator simulations, while the published PNAS relative-rate measurements exercise the separate external-data interoperability and provenance path. Appendix~\ref{app:limitations} gives the consolidated physical-validation boundary.

\section{Detailed Limitations and Scope}
\label{app:limitations}
This section consolidates the claim boundaries that are intentionally kept compact in the main Discussion. It does not introduce new experimental evidence.

\subsection{Candidate selection and generalization}
The 27 Qwen3 selector-oracle matches are model--budget operating points under one frozen calibration/selection/evaluation split, not 27 independent statistical replications. The post-hoc evaluation oracle is diagnostic only and never changes the selected candidate. The English-LAMBADA probe is stricter in a different direction: all candidates and the WikiText selection decision are frozen before LAMBADA evaluation. Its 6/6 candidate-oracle matches therefore support transfer of the \emph{candidate choice} to one secondary English corpus, but they do not establish broad task, domain, language, or distribution-shift generalization. Appendix~\ref{app:qwen-cross-corpus} gives the full probe construction and values.

\subsection{Local structural budgets are not whole-model compression ratios}
Qwen3 molecularization changes eight selected decoder MLPs rather than the entire model. These correspond to 8/28 decoder MLPs for Qwen3-0.6B and Qwen3-1.7B, and 8/36 for Qwen3-4B. Consequently, a 50\% retained-channel budget removes 14.3\%, 14.3\%, and 11.1\% of decoder-MLP hidden-path weights, respectively, before accounting for untouched attention, embeddings, normalization, and unselected MLPs. Table~\ref{tab:qwen-scope} reports additional operating points. The dense budget sweep is therefore evidence about aggressive compression of a controlled molecularized substructure, not a claim of the same percentage whole-model compression.

\subsection{Resource axes and physical efficiency}
Resource quantities are family- and compiler-specific. Qwen3 budgets are retained hidden-channel fractions in selected MLPs; SmolLM2 reports compiler-estimated species and reactions for its selected Transformer MLP family; Mamba reports architecture-specific molecular-resource, latency, and fuel fractions. These axes should not be numerically merged. Likewise, compiler counts are not measurements of physical energy, wall-clock throughput, density, or cost. One-pot fusion targets autonomy and boundary removal, so it can reduce external scheduling while increasing raw reaction count through explicit clock and gating chemistry.

\subsection{Physicalization evidence boundary}
The reported DSD/DNA studies instantiate concrete domains, strands, complexes, finite inventories, modeled leak, and sequence-aware effective mass-action parameters, but the oscillator interfaces are not externally calibrated from sequence-kinetic measurements and the design has not been validated in a wet-lab experiment. We therefore claim a compiler/model pathway toward physical molecular execution rather than a measured molecular accelerator. Appendix~\ref{app:autonomy} gives the complete DNA realization, robustness, redesign, and evidence-boundary details, including the distinction between the external measured-rate interoperability fixture and validation of the proposed oscillator.

\section{Acronyms and Technical Abbreviations}
\label{app:acronyms}
This section expands the technical abbreviations used throughout the paper. Proper software and model names such as PyTorch, JAX, Qwen3, SmolLM2, Mamba, Peppercorn, and Multistrand are names rather than abbreviations and are therefore not expanded here.

\begin{description}
\item[AI] artificial intelligence; used broadly for learned models and in the AI-use disclosure.
\item[CE] cross-entropy; a token-level training loss used alongside distillation terms.
\item[CRN] chemical reaction network; the reaction-level intermediate representation used for molecular programs.
\item[DAG] directed acyclic graph; used in the compiler graph-fusion conformance example.
\item[DARTS] Differentiable Architecture Search; a representative differentiable neural architecture search method discussed in related work.
\item[DNA] deoxyribonucleic acid; the physical molecular substrate used for strand-displacement realizations.
\item[DRAM] dynamic random-access memory; used only as a digital-memory comparison in the motivation discussion.
\item[DSD] DNA strand displacement; the molecular mechanism used to realize CRN-level behavior with DNA complexes and strands.
\item[EOS] end-of-sequence; tokenizer separator used when deterministically packing LAMBADA documents into fixed-length evaluation windows.
\item[FLOP] floating-point operation; used as a conventional digital-compute cost reference. A FLOP count is distinct from the compiler-derived molecular resource quantities optimized here.
\item[GLU] gated linear unit; the feed-forward gating family from which SwiGLU is derived.
\item[JIT] just-in-time; compilation mode supported by optional numerical backends.
\item[KL] Kullback--Leibler; the divergence used in the distillation objective.
\item[LAMBADA] LAnguage Modeling Broadened to Account for Discourse Aspects; the broad-context word-prediction dataset used here only as a frozen secondary-corpus evaluation probe~\citep{paperno2016lambada}.
\item[KinDA] Kinetic DNA strand-displacement analyzer; an optional sequence/pathway-aware DSD kinetic-analysis tool.
\item[LM] language model; used when referring to causal language-model evaluation.
\item[LLM] large language model; used for modern large-scale pretrained language models and pruning literature.
\item[MAS] molecular architecture search; the compiler-aware candidate-generation stage proposed in this work.
\item[ML] machine learning; used as a general category when separating learned-model evidence from compiler and physicalization evidence.
\item[MLP] multilayer perceptron; the Transformer feed-forward modules selected for the Qwen3 and SmolLM2 studies.
\item[MSE] mean-squared error; an auxiliary block-level fidelity metric reported in the mechanism study.
\item[NAS] neural architecture search; the broader digital architecture-search literature to which MAS is compared.
\item[NLL] negative log-likelihood; the primary whole-model language-model fidelity metric reported in the pretrained-model experiments.
\item[ODE] ordinary differential equation; the deterministic mass-action dynamical system induced by a CRN.
\item[PIL] Pepper Intermediate Language; a text representation for domain-level strand-displacement systems used by Peppercorn-compatible tooling.
\item[PNAS] Proceedings of the National Academy of Sciences; journal abbreviation used when discussing the external measured-rate reference.
\item[SiLU] sigmoid linear unit; the smooth activation used in the gated MLPs considered here.
\item[SSM] state-space model; the sequence-model family represented by Mamba in the architecture-transfer study.
\item[SwiGLU] Swish-gated linear unit; a GLU-family feed-forward block combining a Swish/SiLU gate with a multiplicative branch.
\end{description}

\paragraph{License abbreviations.}
CC BY means Creative Commons Attribution, CC BY-SA means Creative Commons Attribution--ShareAlike, and GFDL means GNU Free Documentation License. ``MIT'' refers to the MIT License. These abbreviations appear in Appendix~\ref{app:datasets-models} when recording public-resource license metadata.

\section{Datasets and Pretrained Models}
\label{app:datasets-models}
This section records the public datasets and pretrained checkpoints used by the reported language-model experiments. The exact repository identifiers are included to disambiguate similarly named resources. License labels below reproduce the corresponding public repository/model-card metadata as checked on September 23, 2026; downstream users should consult the original terms for authoritative licensing information.

\subsection{Datasets}
\begin{table}[H]
\centering
\caption{Public text datasets used in the paper. ``Role'' describes their use in the reported experiments, not the original dataset's intended use.}
\label{tab:datasets-provenance}
\begin{tabular}{@{}p{0.25\linewidth}p{0.34\linewidth}p{0.33\linewidth}@{}}
\toprule
Resource & Provenance and role & License metadata \\
\midrule
\href{https://huggingface.co/datasets/Salesforce/wikitext}{\texttt{Salesforce/}}\newline\href{https://huggingface.co/datasets/Salesforce/wikitext}{\texttt{wikitext}}\newline\texttt{wikitext-2-}\newline\texttt{raw-v1}
& WikiText-2, introduced by \citet{merity2017pointer}; English text from verified Good and Featured Wikipedia articles. Used for pretrained-model calibration/adaptation and held-out evaluation, with the Qwen3 study assigning train/validation/test to calibration/selection/evaluation respectively.
& Hugging Face dataset metadata lists CC BY-SA 3.0 and GFDL. \\
\addlinespace
\href{https://huggingface.co/datasets/EleutherAI/lambada_openai}{\texttt{EleutherAI/}}\newline\href{https://huggingface.co/datasets/EleutherAI/lambada_openai}{\texttt{lambada\_openai}}\newline\texttt{en}/\texttt{test}
& OpenAI-preprocessed form of the LAMBADA test set introduced by \citet{paperno2016lambada}. Used only as a frozen secondary-corpus evaluation probe; it is not used for adaptation, MAS, saliency construction, or candidate selection.
& Repository metadata lists MIT; the dataset card describes the release as ``Modified MIT.'' The original \href{https://huggingface.co/datasets/cimec/lambada}{\texttt{cimec/lambada}} card lists CC BY 4.0. \\
\bottomrule
\end{tabular}
\end{table}

\subsection{Pretrained models}
\begin{table}[H]
\centering
\caption{Pretrained checkpoints used in the paper. Parameter counts in model names are nominal family labels.}
\label{tab:model-provenance}
\begin{tabular}{@{}p{0.29\linewidth}p{0.39\linewidth}p{0.24\linewidth}@{}}
\toprule
Checkpoint(s) & Architecture and role & License metadata \\
\midrule
\href{https://huggingface.co/Qwen/Qwen3-0.6B-Base}{\texttt{Qwen3-0.6B-Base}}\newline
\href{https://huggingface.co/Qwen/Qwen3-1.7B-Base}{\texttt{Qwen3-1.7B-Base}}\newline
\href{https://huggingface.co/Qwen/Qwen3-4B-Base}{\texttt{Qwen3-4B-Base}}
& Dense Qwen3 base language models \citep{yang2025qwen3}. Used for the scale-transfer, dense selected-MLP budget, selector-guard, intervention-scope, and frozen LAMBADA transfer experiments.
& Apache License 2.0 on each exact model card. \\
\addlinespace
\href{https://huggingface.co/HuggingFaceTB/SmolLM2-135M}{\texttt{HuggingFaceTB/}}\newline\href{https://huggingface.co/HuggingFaceTB/SmolLM2-135M}{\texttt{SmolLM2-135M}}
& 135M-parameter SmolLM2 Transformer-family causal language model \citep{allal2025smollm2}. Used for matched-treatment attribution of substrate adaptation, structural commitment, candidate choice, and post-commit recovery.
& Apache License 2.0. \\
\addlinespace
\href{https://huggingface.co/state-spaces/mamba-130m-hf}{\texttt{state-spaces/}}\newline\href{https://huggingface.co/state-spaces/mamba-130m-hf}{\texttt{mamba-130m-hf}}
& Transformers-compatible mirror of the Mamba 130M selective state-space checkpoint \citep{gu2024mamba}; its model card states that the checkpoint is unchanged while configuration/tokenizer files are supplied for Transformers compatibility. Used for architecture-transfer and width/width+rank experiments.
& The upstream \href{https://huggingface.co/state-spaces/mamba-130m}{\texttt{state-spaces/}}\allowbreak\href{https://huggingface.co/state-spaces/mamba-130m}{\texttt{mamba-130m}} checkpoint is tagged Apache License 2.0; the \texttt{-hf} mirror does not itself display a license tag, so we report the upstream checkpoint license rather than infer a separate one. \\
\bottomrule
\end{tabular}
\end{table}

\paragraph{Resource provenance versus scientific citation.}
The citations above identify the papers introducing the datasets/model families; the repository identifiers identify the concrete artifacts loaded by the experiments. Appendix~\ref{app:protocol} specifies the split assignments, sequence counts, and frozen evaluation protocol, while Appendix~\ref{app:external-software} records the software used to load and execute these artifacts.

\section{Experimental Protocol and Evidence Provenance}
\label{app:protocol}
\subsection{Data splits}
Qwen3 experiments use \texttt{Salesforce/wikitext}, configuration \texttt{wikitext-2-raw-v1}~\citep{merity2017pointer}. Training rows provide calibration tokens, validation rows provide candidate-selection tokens, and test rows provide final evaluation tokens. Exact token-row overlap across roles is rejected. The final dense sweep uses 16/16/256 sequences of length 128, corresponding to 32,768 untouched evaluation tokens per operating point. The secondary-corpus transfer probe uses \texttt{EleutherAI/lambada\_openai}, configuration \texttt{en}, split \texttt{test}~\citep{paperno2016lambada}. Because most LAMBADA documents are shorter than 128 tokens, probe documents are deterministically concatenated with tokenizer EOS separators and partitioned into 256 non-overlapping 128-token windows. This packing applies only to the evaluation-only probe; it cannot affect WikiText adaptation, candidate construction, or selection.

\subsection{Frozen Qwen3 hyperparameters}
The scale-transfer and dense-budget studies use the same frozen settings: eight evenly spaced MLP layers; distillation/MAS/recovery steps 6/24/8; distillation and recovery learning rate $10^{-4}$; architecture-only MAS learning rate $10^{-2}$; gradient clip 1.0; resource-aware neutral MAS initialization; and an independent selector guard. Qwen3 dense budgets are 90/80/$\ldots$/10\% retained hidden channels of the selected MLPs. Appendix~\ref{app:results} separately reports how this local intervention maps to decoder-wide MLP weight removal; it is never interpreted as whole-model compression.

\subsection{Result traceability}
Appendix~\ref{app:datasets-models} records exact public resource identifiers, scholarly citations, and license metadata; Appendix~\ref{app:acronyms} expands technical abbreviations. Numerical values in the manuscript were traced to and cross-checked against experiment logs and recorded outputs retained by the authors. Quantitative figures were generated from those recorded outputs using deterministic plotting scripts. This protocol description is intended to make the evaluation design and evidence provenance explicit without depending on implementation-specific file names.

\subsection{Evidence boundaries}
Qwen3 ``budget'' denotes retained hidden-channel fraction of the selected MLPs; SmolLM2 and Mamba use different compiler-specific resource quantities and are reported on their native resource axes. Autonomous DSD/clock results are tagged by evidence type, and the published DNA-rate reference is retained as a separate provenance/interoperability artifact. Appendix~\ref{app:limitations} states the consolidated physical-validation boundary.

\end{document}